\documentclass[letterpaper]{article} 
\usepackage{aaai2027} 
\usepackage[hyphens]{url}  
\usepackage{graphicx} 
\usepackage{natbib}  
\usepackage{caption} 
\usepackage{algorithm}
\usepackage{algpseudocode}
\usepackage{amsmath}
\usepackage{amssymb}
\usepackage{booktabs}
\usepackage{multirow}
\usepackage{graphicx}

\newcommand{\given}{\,\vert\,}
\newcommand{\proposed}{\textsf{AbAgTokens}}

\usepackage{newfloat}
\usepackage{listings}
\DeclareCaptionStyle{ruled}{labelfont=normalfont,labelsep=colon,strut=off} 
\floatstyle{ruled}
\newfloat{listing}{tb}{lst}{}
\floatname{listing}{Listing}

\usepackage{booktabs}

\title{Free-Energy-Inspired Tokenization of Antibody--Antigen Complexes}

\author{
    Junseok Lee,
    Yunhak Oh,
    Namkyeong Lee,
    Hyunchul Kim,
    Chanyoung Park\corresponding
}

\affiliations{
    Korea Advanced Institute of Science \& Technology (KAIST), Republic of Korea\\
    \{junseoklee, yunhak.oh, namkyeong96, khchul, cy.park\}@kaist.ac.kr
}

\begin{document}

\maketitle

\begin{abstract}
Discrete structural representations provide a crucial foundation for applying modern machine learning frameworks, including language modeling and large multimodal models, to protein structures and their integration with sequences and functional annotations. Despite the central role of antibodies in therapeutic development, effective tokenization of antibody--antigen complex structures remains a challenging problem. In particular, accurately capturing binding sites is difficult due to their high sensitivity to local geometric and energetic perturbations. To address this challenge, we propose a structure tokenization method that preserves binding-relevant compatibility signals during token-based reconstruction. Motivated by a free-energy decomposition of the antibody–antigen complex, we introduce two complementary consistency objectives: a sequence-compatibility term based on inverse-folding distributions and a structural-compatibility term based on distogram distributions. Both are obtained from decoder heads already present in the tokenizer, requiring no additional pretrained scoring model or architectural modification. We evaluate the proposed method on the Rosetta AntibodyDesign (RAbD) benchmark, 
demonstrating substantial improvements in Binding-lDDT and DockQ, reductions in I-RMSD, and transfer of the resulting tokens to downstream antibody modeling.
The source code for \proposed~is available at \url{https://github.com/Junseok0207/AbAgTokens} 
\end{abstract}

\section{Introduction}

Proteins fold into three-dimensional structures that determine their
biological functions. Although protein language models
(PLMs)~\cite{proteinbert,esm2,AntiBERTa} capture rich evolutionary and
functional signals from amino acid sequences, they do not explicitly
represent the spatial information essential to protein function.

Recent methods address this limitation by discretizing structures into
protein structure tokens. SaProt~\cite{saprot} uses Foldseek
tokens~\cite{foldseek} to augment protein language models, while
ESM3~\cite{esm3} employs a VQ-VAE-based structure tokenizer to jointly
model sequence, structure, and function. These advances demonstrate the utility of discrete structural representations for protein modeling and generation.

Despite recent advances in PST models, their application to antibodies—a central class of proteins in therapeutic development—remains underexplored. 
Rational antibody design necessitates the precise modeling of antibody--antigen (Ab--Ag) complexes, where binding affinity and specificity are dictated by intricate, fine-grained intermolecular interactions. 
This complexity poses unique challenges that extend beyond conventional single-protein representations, demanding tokenization methods capable of explicitly capturing relational geometries and interaction-specific features at the Ab--Ag interface.

\begin{figure}[t]
  \centering
  \includegraphics[width=0.8\linewidth]{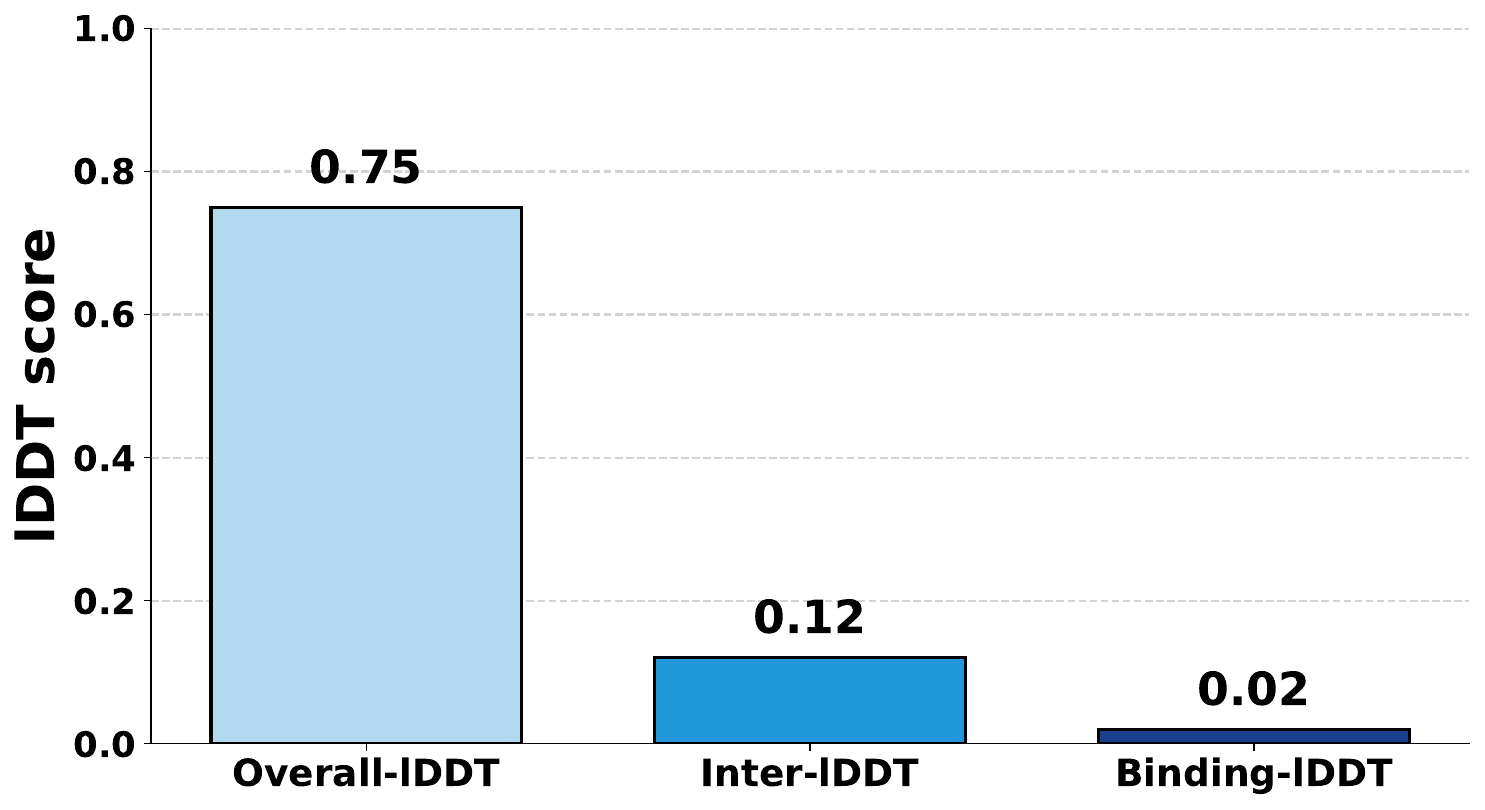}
\caption{Comparison of overall vs. inter-chain structural accuracy with the ESM3-ST on Ab--Ag complexes. Overall-lDDT is computed over all residue pairs (standard $15$~\AA{} inclusion radius) and is dominated by intra-chain pairs, whereas Inter-lDDT and Binding-lDDT ($10$~\AA{} radius) isolate cross-chain and interface geometry. The gap reveals the difficulty of reconstructing interface geometry.}
    \label{fig:motivation}
\end{figure}

To substantiate this observation, we evaluate the local Distance Difference Test (lDDT) performance of the ESM3 Structure Tokenizer (ESM3-ST) on Ab--Ag complexes using three complementary metrics: Overall-lDDT for entire structural accuracy, Inter-lDDT for cross-chain structural accuracy, and Binding-lDDT for local geometry at the binding interface.
As illustrated in Figure~\ref{fig:motivation}, we observe that ESM3-ST performs poorly in this regime. 
In particular, it fails to adequately represent the structural complexity of Ab--Ag complexes, especially at binding interfaces. 
We hypothesize that this limitation arises because current objectives predominantly reward local geometric reconstruction and do not explicitly emphasize intermolecular interface preservation.
As a result, these models exhibit a pronounced discrepancy between overall- and inter-chain lDDT scores, indicating a substantial gap in their ability to encode binding-relevant information.

Motivated by these findings, we propose a novel Ab--Ag complex structure tokenization framework, named \proposed, that explicitly models inter-chain interactions through two complementary consistency objectives. The first, \textit{structure-induced energetic consistency}, is motivated by the energetic changes induced by structural variation at the Ab--Ag interface. Rather than directly evaluating physical binding energy, we use a free-energy decomposition to derive two tractable consistency signals from decoder heads already present in the tokenizer: inverse-folding distributions that capture sequence compatibility and distogram distributions that capture structural compatibility. The second, \textit{representation-level relational consistency}, expresses inter-chain residue relationships as pairwise similarities in the encoder representation space and enforces agreement between the original and reconstructed structures, supplying a signal complementary to the energetic one. By combining these two objectives, \proposed~substantially improves reconstruction of the Ab--Ag binding interface.

To summarize, our contributions are three-fold:
\begin{itemize}
    \item We introduce an Ab--Ag-specific protein structure tokenizer with two complementary objectives: structure-induced energetic consistency, which aligns inverse-folding and distogram distributions between the original and reconstructed token paths, and representation-level relational consistency, which preserves inter-residue similarity patterns in the encoder space.
    \item Both objectives reuse components already present in the tokenizer, introducing neither an additional pretrained model nor an inference-time architectural change. It is therefore applicable to any VQ-VAE--based structure tokenizer, which we verify on two backbones (ESM3-ST and AminoAseed).
    \item We show that \proposed~substantially improves interface reconstruction on the RAbD benchmark and that the resulting tokens transfer to downstream binding affinity prediction and antibody sequence modeling.
\end{itemize}
To our knowledge, this is among the first studies to formulate explicit Ab–Ag interface preservation as a training objective for discrete protein structure tokenization.

\section{Related Works}
\noindent \textbf{Protein Structure Tokenization.}
Protein structure tokenization (PST) discretizes continuous three-dimensional protein structures into finite vocabularies for efficient learning. Early work such as FoldSeek~\cite{foldseek} introduced 3D interaction (3Di) tokens with a small codebook, enabling fast structure alignment at the cost of fine-grained structural detail, while subsequent learning-based approaches~\cite{protokens,foldtoken4} improved expressiveness through probabilistic or hierarchical vector quantization. More recently, ESM3~\cite{esm3} demonstrated that VQ-VAE--style structure tokens can effectively enhance large-scale multimodal protein language models. However, existing methods are primarily designed to encode the structures of individual protein chains and do not explicitly preserve the inter-chain geometry and binding-relevant interactions that characterize Ab--Ag complexes.

\smallskip
\noindent \textbf{Inverse Folding.}
Protein inverse folding models~\cite{proteinmpnn,esmif} are designed to predict amino acid sequences compatible with a given backbone structure. Beyond this original purpose, recent studies~\cite{esmif_ab} have shown that the logits produced by these models can serve as effective zero-shot predictors of protein stability or folding energetics, with applications including therapeutic antibody design against SARS-CoV-2 and supporting theoretical analyses~\cite{zero_inv}. However, prior work has not explored inverse-folding distributions as a consistency signal for preserving structure-conditioned sequence compatibility between an original Ab--Ag complex and its token-based reconstruction. 

\section{Problem Statement}
\label{sec:problem}
The target task of this paper is to quantize an antibody--antigen (Ab--Ag) complex backbone structure 
\( x \in \mathbb{R}^{L \times 4 \times 3} \), where \( L \) denotes the number of residues and each residue is represented by four backbone atoms in three-dimensional space, into a discrete structure token sequence \( q \in \{1, \ldots, K\}^{L} \).
The resulting discrete tokens are required to preserve both the geometric characteristics of the structure and the binding-relevant information of the Ab--Ag complex.

Specifically, given an Ab--Ag complex backbone structure \( x \), we adopt a vector-quantized encoding scheme to obtain discrete structure tokens and reconstruct the input structure as follows:
\begin{equation}
\small
h = f(x), \,\,\,\,\,\,q_i = \operatorname*{arg\,min}_{k \in \{1, \ldots, K\}} \lVert h_i - c_k \rVert_2,\,\,\,\,\,\, \hat{x} = \rho(g(c_q)).
\label{eq1}
\end{equation}
Here, the encoder \( f(\cdot) \) maps the input structure into a continuous representation \( h \in \mathbb{R}^{L \times d} \), where \( d \) is the latent dimensionality. Each latent vector \( h_i \) is discretized by assigning it to the index of the nearest entry in a learned codebook \( \mathcal{C} = \{c_k\}_{k=1}^{K} \) via vector quantization, and \( c_q := (c_{q_1}, \ldots, c_{q_L}) \in \mathbb{R}^{L \times d} \) denotes the sequence of codebook vectors indexed by \( q \).
The decoder \( g(\cdot) \) maps the codebook vectors \( c_q \) to per-residue hidden features, 
from which the inverse folding and distogram logits used in Section~\ref{sec:sc} are computed.
A structure head \( \rho(\cdot) \) then converts these features into 3D backbone coordinates, yielding the reconstructed Ab--Ag complex structure \( \hat{x} \).

To learn the structure tokenizer, we optimize the standard VQ-VAE objective with a straight-through estimator:
\begin{equation}
\label{eq:vq_objective}
\small
\mathcal{L}_{\mathrm{VQ}}
= \sum_{i=1}^{L} \left\| \mathrm{sg}[h_i] - c_{q_i} \right\|_2^2
+ \alpha \sum_{i=1}^{L} \left\| h_i - \mathrm{sg}[c_{q_i}] \right\|_2^2
+ \mathcal{L}_{\mathrm{recon}},
\end{equation}
where $\alpha$ controls the relative weight of the commitment loss, $c_{q_i} \in \mathcal{C}$ denotes the codebook vector selected by vector quantization at position $i$, and $\mathrm{sg}[\cdot]$ is the stop-gradient operator. The first term corresponds to the codebook loss, which updates the codebook embeddings toward the encoder outputs, while the second term is the commitment loss that encourages the encoder representations to commit to the selected codebook entries.
The reconstruction loss \( \mathcal{L}_{\mathrm{recon}} \) enforces faithful reconstruction of the original Ab--Ag complex and follows the ESM3-ST formulation, consisting of (i) geometric distance and direction losses for accurate backbone reconstruction, (ii) binned distance and direction classification losses to stabilize early training, and (iii) an inverse folding token prediction loss that provides an auxiliary sequence-level signal.


\begin{figure}[h]
  \centering
  \includegraphics[width=0.85\linewidth]{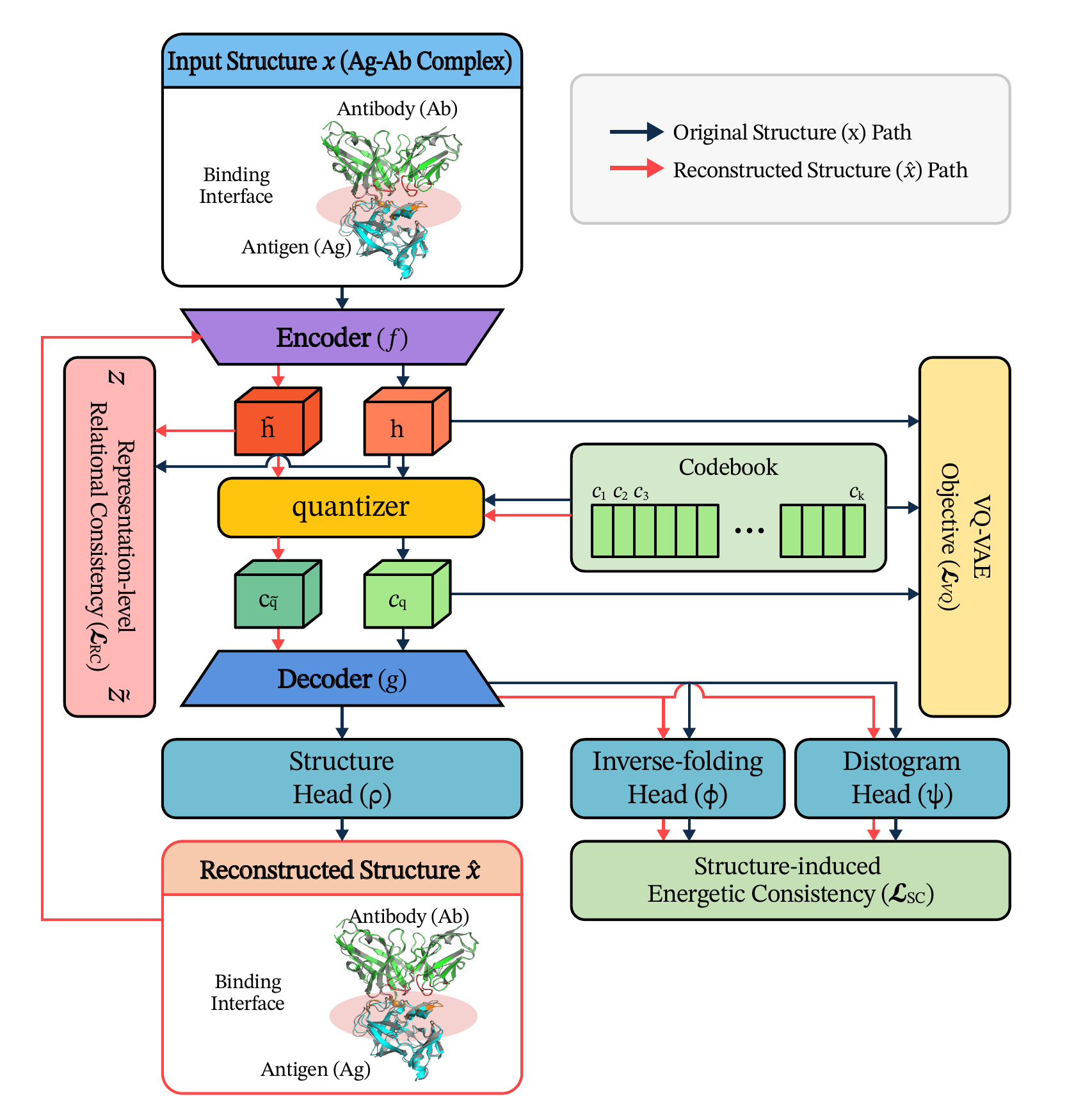}
\caption{
Overview of \proposed.
The input complex $x$ is encoded, quantized, and reconstructed as
$\hat{x}$ through the standard VQ-VAE path.
During training, $\hat{x}$ is re-encoded to obtain a reconstructed structure path. $\mathcal{L}_{\mathrm{SC}}$ aligns inverse-folding and distogram
distributions between the two token paths, while  $\mathcal{L}_{\mathrm{RC}}$ aligns pairwise similarity patterns in the encoder space, emphasizing poorly reconstructed residue pairs.
Both consistency objectives are removed at inference.
}
    \label{fig:architecture}
\end{figure}

\section{Methods: \proposed}
While the standard VQ-VAE objective enables discrete structure tokenization with high geometric fidelity, it often fails to capture inter-chain relationships, particularly at Ab--Ag binding sites where interactions between residues across chains are critical. To address this limitation, we propose \proposed, a novel structure tokenization framework that explicitly models residue-level relationships between antibody and antigen chains. 
Our key idea is that token-based reconstruction should preserve binding-relevant inter-chain relationships through two complementary forms of consistency. At the structural level, we align energy-inspired decoder distributions between the original and reconstructed complexes (Section~\ref{sec:sc}); at the representation level, we preserve pairwise relational patterns in the encoder space (Section~\ref{sec:rc}). The overall workflow is illustrated in Figure~\ref{fig:architecture}.

\subsection{Structure-induced Energetic Consistency}
\label{sec:sc}

Structural variations at the Ab--Ag interface can induce changes in binding energetics, but directly incorporating physics-based energy calculations into tokenizer training is computationally expensive. We therefore seek tractable decoder-level signals that remain sensitive to binding-relevant structural perturbations. To motivate such signals, we use a free-energy decomposition that separates sequence-conditioned compatibility from sequence-independent structural compatibility. We then instantiate these components using inverse-folding and distogram distributions and enforce their consistency between the original and reconstructed complexes. In our formulation, these distributions serve as energy-inspired compatibility signals rather than calibrated estimates of physical binding free energy.

We consider a fixed amino acid sequence $a$ and analyze how changes in the backbone structure affect the associated free energy. Following standard thermodynamic assumptions, the conditional distribution of backbone structures $x$ given sequence $a$ is modeled by a Boltzmann distribution,
\begin{equation}
\small
p(x\given a, \beta) = Z_a^{-1} \exp\!\left(-\beta H_a(x)\right),
\end{equation}
where $H_a(x)$ denotes the structure-dependent free energy,
$Z_a$ is the partition function, and $\beta=(k_BT)^{-1}$ is the
inverse temperature. For two structures $x$ and $x'$ corresponding
to the same sequence, their free-energy difference can therefore be
written as
\begin{equation}
\small
\beta \Delta H_a(x \rightarrow x')
= - \log \frac{p(x'\given a,\beta)}{p(x\given a,\beta)}.
\end{equation}

Direct estimation of $p(x\given a)$ is intractable in practice. Instead, inverse folding models provide estimates of the structure-conditioned sequence likelihood $p_\theta(a\given x)$. Using Bayes' theorem, we can rewrite
\begin{equation}
\small
p_\theta(x\given a)
\propto p_\theta(a\given x)\, p_\theta(x).
\end{equation}
Approximating the physical conditional distribution
$p(x\given a)$ with the learned distribution
$p_\theta(x\given a)$ motivates the following decomposition:
\begin{equation}
\small
\label{equ:energy}
\beta \Delta H_a(x \rightarrow x')
\approx
- \log \frac{p_\theta(a\given x')}{p_\theta(a\given x)}
- \log \frac{p_\theta(x')}{p_\theta(x)}.
\end{equation}
Eq.~\ref{equ:energy} motivates two complementary signals associated with structural variation. The first captures changes in structure-conditioned sequence compatibility through inverse-folding distributions, while the second motivates a geometry-dependent structural-compatibility objective instantiated using distogram distributions. 
\smallskip
\noindent \textbf{1) Sequence-compatibility term.}
The first term in Eq.~\ref{equ:energy} represents structure-conditioned sequence compatibility. Inverse folding models parameterize $p_\theta(a\given x)$ through residue-level logits $\phi_i(x)$, such that
\begin{equation}
\small
\label{equ:if}
\log p_\theta(a\given x)
= \sum_{i=1}^{L} \log \mathrm{softmax}(\phi_i(x))_{a_i}.
\end{equation}
Although Eq.~\ref{equ:if} evaluates the likelihood assigned to the native amino acid $a_i$, we match the full softmax distributions in practice, providing a denser consistency signal than matching only the probability of the native residue.
Given the reconstructed structure $\hat{x}$, we re-encode it as
$\tilde{h}=f(\hat{x})$ and obtain reconstructed-path tokens
$\tilde{q}_i=\operatorname*{arg\,min}_{k\in\{1,\ldots,K\}}
\|\tilde{h}_i-c_k\|_2$.
We then compare decoder distributions produced from the original token
path $c_q$ and the re-encoded reconstruction path $c_{\tilde q}$.
For both consistency terms, gradients are stopped through the
distributions produced by the original token path, which serve as fixed
targets for the reconstructed path.
Since binding specificity is determined at the Ab--Ag interface, we
further restrict the objective to the set of binding interface residues
$B$, defined as the residues having at least one heavy atom within
$10$~\AA{} of a heavy atom of a residue in the partner chain in the
native structure $x$.
The set is computed once per complex and held fixed throughout training and evaluation. This yields
\begin{equation}
\label{eq:if_consistency}
\small
\ell_{\mathrm{IF}}
= \frac{1}{|B|}\sum_{i \in B}
\mathrm{KL}\Big(
\mathrm{softmax}\big(\phi_i(g(c_q))\big)
\Big\|
\mathrm{softmax}\big(\phi_i(g(c_{\tilde{q}}))\big)
\Big).
\end{equation}

\smallskip
\noindent \textbf{2) Structural-compatibility term.}
The second term in Eq.~\ref{equ:energy},
$-\log \frac{p_\theta(x')}{p_\theta(x)}$,
represents the change in a sequence-independent structural component.
Because the tokenizer does not define a tractable normalized probability
$p_\theta(x)$ over complete structures, we approximate this component
using the collection of pairwise distance distributions produced by the
distogram head. Specifically, for each residue pair $(i,j)$, the
distogram head produces a categorical distribution over distance bins,
parameterized by the pair-level logits $\psi_{ij}(\cdot)$.
Rather than explicitly evaluating the scalar marginal-probability ratio
in Eq.~\ref{equ:energy}, we enforce consistency between these pairwise
distributions for the original and reconstructed token paths.
Inspired by knowledge-based statistical potentials
~\cite{sippl1990calculation,zhou2002distance}, we treat the resulting
distributions as geometry-sensitive compatibility signals.

Analogously to the sequence-compatibility objective, we restrict the structural-compatibility objective to inter-chain residue pairs, which emphasizes compatibility signals associated with inter-chain contacts while reducing the cost of evaluating pairwise KL divergences over all $O(L^2)$ pairs. For $\ell_{\mathrm{dist}}$, we include all inter-chain contact pairs $P = \{(i,j) : \mathrm{chain}(i) \neq \mathrm{chain}(j),\ d(i,j) \le 10~\text{\AA}\}$, i.e., residues on different chains in contact in the native structure $x$. Enforcing consistency between the distogram distributions of the original and reconstructed token paths, we obtain
\begin{equation}
\small
\label{equ:distogram}
\ell_{\mathrm{dist}}
= \frac{1}{|P|}\sum_{(i,j) \in P}
\mathrm{KL}\Big(
\mathrm{softmax}\big(\psi_{ij}(g(c_q))\big)
\Big\|
\mathrm{softmax}\big(\psi_{ij}(g(c_{\tilde{q}}))\big)
\Big).
\end{equation}

\smallskip
We emphasize that our framework introduces no separate, externally trained model. Both $\phi_i(\cdot)$ and $\psi_{ij}(\cdot)$ are produced by heads that the ESM3-ST already incorporates as part of its reconstruction objective (cf.\ terms (iii) and (ii) in Section~\ref{sec:problem}), and are jointly fine-tuned with the rest of the tokenizer on Ab--Ag complexes. Our contribution lies in repurposing these existing decoder heads as complementary, energy-inspired consistency signals. The overall structure-induced energetic consistency loss combines the two terms as
\begin{equation}
\label{eq:sc_objective}
\small
\mathcal{L}_{\mathrm{SC}}
= \lambda_{\mathrm{IF}} \cdot \ell_{\mathrm{IF}} + \ell_{\mathrm{dist}},
\end{equation}
where $\lambda_{\mathrm{IF}}$ balances the relative contributions of the two terms.
By minimizing the Kullback--Leibler divergence between these distributions, the proposed tokenizer aligns sequence- and geometry-dependent compatibility signals between the original and reconstructed token paths. 

\subsection{Representation-level Relational Consistency}
\label{sec:rc}

Complementary to energetic consistency, we encourage the tokenizer to preserve inter-chain residue relationships in the encoder representation space, i.e., the space of $h$ in Eq.~\ref{eq1}. We define the ``relationship" between residues as their ``similarity" in this space, and enforce a relational consistency loss that aligns pairwise similarity patterns computed from the original and reconstructed structures.
Let $\tilde{h} = f(\hat{x})$ denote the encoder representation of the reconstructed structure, and let $z_i = h_i / \lVert h_i \rVert_2$ and $\tilde{z}_i = \tilde{h}_i / \lVert \tilde{h}_i \rVert_2$ be the row-wise normalized representations for $x$ and $\hat{x}$, respectively. We compute pairwise similarity matrices for both representations:
\begin{equation}
\label{eq:representation_similarity}
\small
S = z \cdot z^\top, \qquad \tilde{S} = \tilde{z} \cdot \tilde{z}^\top,
\end{equation}
where $S_{ij}$ measures the cosine similarity between residues $i$ and $j$ in the representation space.
Rather than treating all residue pairs equally, we weight each pair by its reconstruction error, $w_{ij} = 1 - l_{ij}$, where $l_{ij}$ is the per-pair lDDT score computed from the deviation of the reconstructed $\mathrm{C}\alpha$--$\mathrm{C}\alpha$ distance from the native one.
Pairs reconstructed within $0.5$~\AA{} thus receive zero weight, while pairs off by more than $4$~\AA{} receive full weight.
Since intra-chain geometry is generally reconstructed more accurately by the base tokenizer, this weighting preferentially emphasizes poorly reconstructed residue pairs, many of which occur across chains and near the binding interface, without requiring an explicit mask.
The weights depend on the current reconstruction $\hat{x}$, but are detached from the computation graph and treated as constants, so no gradient flows through $w_{ij}$.
We then define the relational consistency loss as:
\begin{equation}
\label{eq:relational_consistency}
\small
\mathcal{L}_{\mathrm{RC}}
= \frac{1}{N} \sum_{i,j}
w_{ij} \left( S_{ij} - \tilde{S}_{ij} \right)^{2},
\end{equation}
where $N$ is the total number of residue pairs.
This penalizes discrepancies between the pairwise similarity structures induced by the original and reconstructed representations, with emphasis on poorly reconstructed geometry.
Since our encoder $f$ learns geometry features of residues, matching the relational patterns encourages the tokenizer to preserve relational interaction geometry in the representation space.

\subsection{Overall Objective}
\label{sec:overall_objective}
We combine the geometric reconstruction objective with the proposed energetic and relational consistency constraints to form the final training objective for \proposed. Specifically, the overall loss is defined as
\begin{equation}
\label{eq:total_objective}
\small
\mathcal{L}
= \mathcal{L}_{\mathrm{VQ}}
+ \lambda_{\mathrm{SC}} \cdot \mathcal{L}_{\mathrm{SC}}
+ \lambda_{\mathrm{RC}} \cdot \mathcal{L}_{\mathrm{RC}},
\end{equation}
where $\mathcal{L}_{\mathrm{VQ}}$ denotes the standard VQ-VAE objective for structure tokenization, $\mathcal{L}_{\mathrm{SC}}$ enforces consistency of energy-inspired decoder signals at the structural level (Section~\ref{sec:sc}), and $\mathcal{L}_{\mathrm{RC}}$ enforces relational consistency in the representation space (Section~\ref{sec:rc}), with $\lambda_{\mathrm{SC}}$ and $\lambda_{\mathrm{RC}}$ controlling their relative contributions.
By jointly optimizing these objectives, \proposed~learns discrete structure tokens that are geometrically faithful, sensitive to binding-relevant compatibility, and relationally consistent, making them well-suited for modeling Ab--Ag complexes.
We emphasize that both consistency terms are training-time constraints only. At inference, tokenizing a complex requires a single forward pass $h = f(x)$ followed by vector quantization, which yields $q$; the re-encoding of $\hat{x}$, the decoder heads $\phi$ and $\psi$, and both consistency losses are never evaluated. \proposed~therefore produces tokens at exactly the same cost as the base tokenizer, and the additional computation is confined to training, where each step requires one extra encoder--decoder pass.

\begin{figure*}[t]
\centering
\begin{minipage}[c]{0.70\textwidth}
  \centering
  \captionof{table}{
  Reconstruction performance on the RAbD benchmark.
  Pretrained tokenizers are included as references; for each backbone,
  we compare standard fine-tuning on Ab--Ag complexes with fine-tuning
  using our proposed consistency objectives.
  Inter-lDDT and Binding-lDDT use a $10$~\AA{} inclusion radius; overall lDDT uses the standard $15$~\AA. I-RMSD is in \AA.
  Fine-tuned results are averaged over three seeds (std in parentheses).
  Asterisks indicate statistically significant differences from the corresponding Standard FT result, regardless of the direction of change (paired $t$-test, $p<0.05$).
  }
  \label{tab:rabd_results}
  \resizebox{\linewidth}{!}{%
  \begin{tabular}{llccccc}
  \toprule
  \textbf{Backbone}
  & \textbf{Training}
  & \textbf{Inter-lDDT} $\uparrow$
  & \textbf{Binding-lDDT} $\uparrow$
  & \textbf{I-RMSD} $\downarrow$
  & \textbf{DockQ} $\uparrow$
  & \textbf{Overall lDDT} $\uparrow$ \\
  \midrule
  ESM3-ST & Pretrained & 0.1228 & 0.0170 & 16.31 & 0.0235 & 0.7516 \\
  AminoAseed & Pretrained & 0.1248 & 0.0179 & 16.55 & 0.0242 & 0.7660 \\
  \midrule
  \multirow{2}{*}{ESM3-ST}
  & Standard FT
  & $0.6480$ {\scriptsize $(0.0019)$}
  & $0.1708$ {\scriptsize $(0.0009)$}
  & $9.605$ {\scriptsize $(0.035)$}
  & $0.1504$ {\scriptsize $(0.0019)$}
  & \textbf{0.7581} {\scriptsize $(0.0009)$} \\
  & + Ours
  & \textbf{0.7074}$^{*}$ {\scriptsize $(0.0041)$}
  & \textbf{0.3047}$^{*}$ {\scriptsize $(0.0117)$}
  & \textbf{7.814}$^{*}$ {\scriptsize $(0.185)$}
  & \textbf{0.1909}$^{*}$ {\scriptsize $(0.0038)$}
  & 0.7430$^{*}$ {\scriptsize $(0.0019)$} \\
  \midrule
  \multirow{2}{*}{AminoAseed}
  & Standard FT
  & 0.6717 {\scriptsize $(0.0066)$}
  & 0.2060 {\scriptsize $(0.0176)$}
  & 8.918 {\scriptsize $(0.178)$}
  & 0.1662 {\scriptsize $(0.0099)$}
  & \textbf{0.7831} {\scriptsize $(0.0047)$} \\
  & + Ours
  & \textbf{0.7103}$^{*}$ {\scriptsize $(0.0016)$}
  & \textbf{0.2812}$^{*}$ {\scriptsize $(0.0062)$}
  & \textbf{7.932}$^{*}$ {\scriptsize $(0.042)$}
  & \textbf{0.1925}$^{*}$ {\scriptsize $(0.0038)$}
  & 0.7660$^{*}$ {\scriptsize $(0.0009)$} \\
  \bottomrule
  \end{tabular}%
  }
\end{minipage}%
\hfill
\begin{minipage}[c]{0.28\textwidth}
  \centering
  \includegraphics[width=\linewidth]{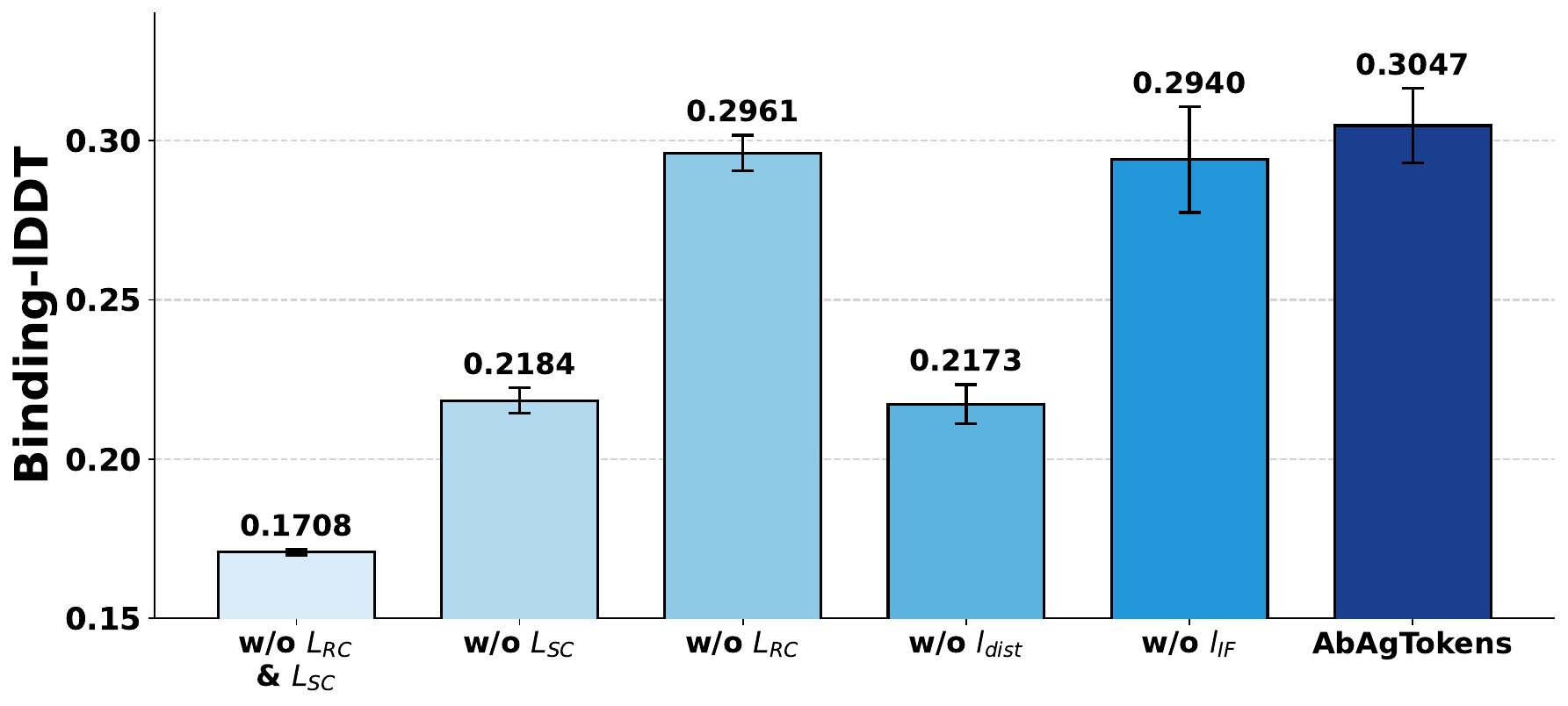}
  \captionof{figure}{Ablation study on the structure-induced energetic consistency loss ($\mathcal{L}_{\mathrm{SC}}$) and its two components ($\ell_{\mathrm{IF}}$ and $\ell_{\mathrm{dist}}$), and the representation-level relational consistency loss ($\mathcal{L}_{\mathrm{RC}}$).}
  \label{fig:ablation}
\end{minipage}
\end{figure*}

\section{Experiments}
\label{sec:experiments}

\noindent \textbf{Datasets.}
We train on antibody--antigen (Ab--Ag) complexes collected from SAbDab~\cite{sabdab} and evaluate on the RAbD benchmark~\cite{rabd}. To prevent data leakage, we follow the splitting protocol of Jin et al.~\cite{jin} and cluster antibodies with MMseqs2~\cite{mmseqs2} by CDRH3 sequence identity, excluding all training complexes belonging to clusters that overlap with RAbD. After filtering, the training, validation, and test sets contain $3{,}640$, $405$, and $57$ complexes, respectively. 

\smallskip
\noindent \textbf{Compared Methods.}
We evaluate the proposed objectives on two VQ-VAE--based protein
structure tokenizers, ESM3-ST~\cite{esm3} and AminoAseed~\cite{aminoaseed}. We restrict comparison to tokenizers that release code supporting fine-tuning under our controlled splits; other PST models such as FoldSeek~\cite{foldseek} and FoldToken~\cite{foldtoken4} are pretrained on PDB-scale corpora whose overlap with RAbD cannot be verified, so comparing their pretrained checkpoints against our fine-tuned models would confound method quality with pretraining exposure. For the same reason, the pretrained rows in Table~\ref{tab:rabd_results} are included only as reference points illustrating the interface-reconstruction limitations of general-purpose tokenizers, and we do not draw conclusions from them. Our primary comparison is instead between standard fine-tuning and fine-tuning with $\mathcal{L}_{\mathrm{SC}}$ and $\mathcal{L}_{\mathrm{RC}}$ within each backbone: both settings start from the same pretrained checkpoint and use identical training data, optimizer, learning-rate schedule, and training budget, differing only in the proposed consistency objectives. 

\smallskip
\noindent \textbf{Evaluation Metrics.}
We evaluate structure reconstruction using lDDT~\cite{lddt}, a
superposition-free measure of local structural accuracy, decomposed into Overall-lDDT over all residue pairs, Inter-lDDT over cross-chain pairs, and Binding-lDDT over residues in the binding interface set $B$ defined in Section~\ref{sec:sc}. Since Overall-lDDT is dominated by the far more numerous intra-chain pairs, the latter two isolate the inter-chain and interface geometry that our objectives target. We additionally report interface RMSD (I-RMSD), the backbone RMSD over the same interface residues $B$ after superposition on the receptor, and DockQ~\cite{dockq}, a composite docking-quality score in $[0,1]$; following the protocol of dyMEAN~\cite{dymean}, DockQ is computed for docking between the antibody and the antigen epitope rather than the full antigen. 

\smallskip
\noindent \textbf{Implementation Details.}
We train all models using the Adam optimizer~\cite{adam} with a learning rate of 0.0001 for a total of 20,000 optimization steps. The first 10,000 steps are used as a warm-up phase, during which both consistency losses are disabled to stabilize representation learning. After warm-up, all loss terms are jointly optimized.
The only additional hyperparameters are the loss weights, which are set to $\lambda_{\mathrm{SC}} = 0.5$ and $\lambda_{\mathrm{RC}} = 1.0$ for the energetic and relational consistency terms, and $\lambda_{\mathrm{IF}} = 0.25$ for the sequence-compatibility term within $\mathcal{L}_{\mathrm{SC}}$.

\begin{figure}[t]
\centering
\begin{minipage}[t]{0.48\columnwidth}
  \centering
  \includegraphics[width=\linewidth]{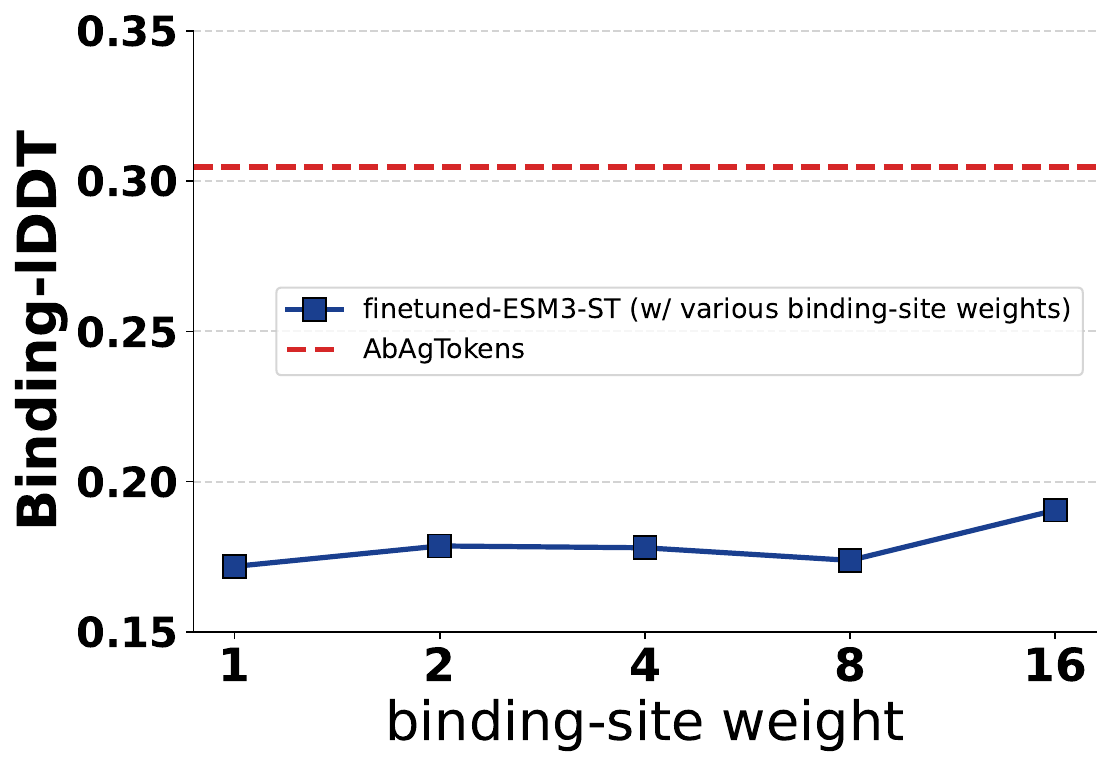}
  \caption{Binding-lDDT of finetuned ESM3-ST with varying binding-site weights. 
  }
  \label{fig:bw_control}
\end{minipage}%
\hfill
\begin{minipage}[t]{0.48\columnwidth}
  \centering
  \includegraphics[width=\linewidth]{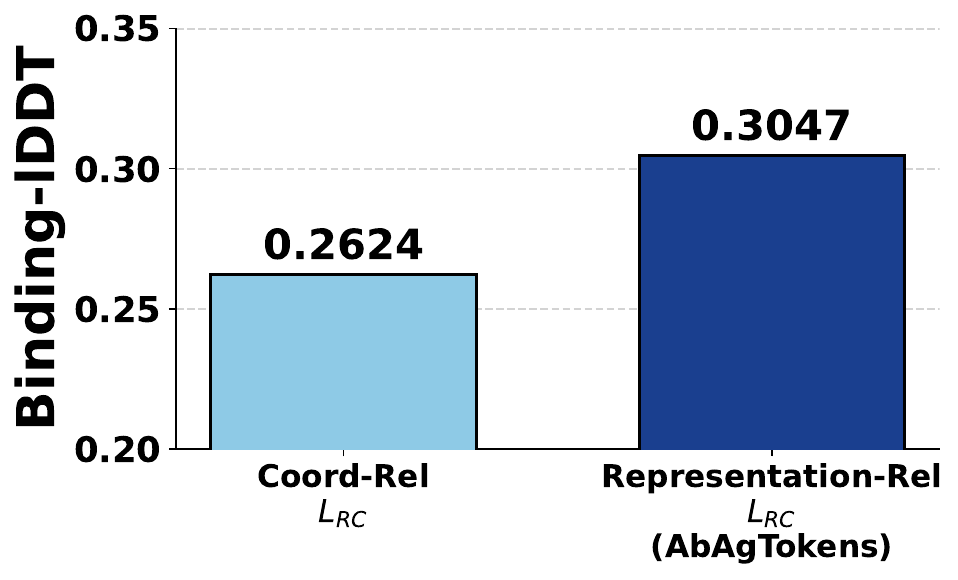}
\captionof{figure}{Binding-lDDT under coordinate-level relational consistency versus \proposed.}
  \label{fig:coord_rel}
\end{minipage}%
\end{figure}

\subsection{Performance Analysis}
Experimental results on the RAbD benchmark are reported in Table~\ref{tab:rabd_results}. From these results, we have the following observations:
(1) Models trained only on single-chain, general-purpose protein data (ESM3-ST and AminoAseed) achieve strong overall lDDT scores, indicating accurate reconstruction of individual chains, yet exhibit substantially degraded performance on Inter-lDDT and Binding-lDDT, illustrating the interface-reconstruction gap that motivates this work.
(2) Fine-tuning the tokenizer on Ab--Ag complex data (Finetuned-ESM3-ST and Finetuned-AminoAseed) significantly improves Inter-lDDT for both backbones, suggesting that the model learns inter-chain interactions to some extent. However, the improvement in Binding-lDDT remains modest, as the reconstruction objective emphasizes local geometric accuracy without explicitly enforcing binding-aware constraints. 
(3) In contrast, \proposed~consistently improves binding-relevant metrics over its fine-tuned counterpart on both backbones. On ESM3-ST, Binding-lDDT increases from 0.1708 to 0.3047, I-RMSD improves from 9.61 to 7.81~\AA, and DockQ rises from 0.1504 to 0.1909; on AminoAseed, the corresponding values are 0.2060 to 0.2812, 8.92 to 7.93~\AA, and 0.1662 to 0.1925. All of these differences are statistically significant (Table~\ref{tab:rabd_results}). These gains are attributable to the proposed structure-induced energetic consistency and representation-level relational consistency objectives, which explicitly emphasize binding-relevant interface information.
(4) The consistency of these gains across two different backbones supports our claim that the proposed objectives are model-agnostic and can be integrated with existing PST architectures.
(5) The modest decrease in overall lDDT is an expected trade-off, as our objectives concentrate the learning signal on the binding interface rather than global structure.

\subsection{Ablation Studies}
To evaluate the contribution of each component in \proposed, we conduct ablation studies, as shown in Figure~\ref{fig:ablation}. We report Binding-lDDT, which directly assesses reconstruction quality at the binding interface. Removing both consistency objectives yields the worst performance, and removing $\mathcal{L}_{\mathrm{SC}}$ degrades Binding-lDDT considerably more than removing $\mathcal{L}_{\mathrm{RC}}$ (0.2184 versus 0.2961), indicating that structure-induced energetic consistency is the primary driver of interface accuracy while relational consistency provides a complementary refinement.
Decomposing $\mathcal{L}_{\mathrm{SC}}$ further, removing either the structural-compatibility term $\ell_{\mathrm{dist}}$ or the sequence-compatibility term $\ell_{\mathrm{IF}}$ degrades Binding-lDDT (to 0.2173 and 0.2940, respectively), and the full model that enforces both achieves the best result (0.3047). This supports the empirical complementarity of the two consistency terms, with $\ell_{\mathrm{dist}}$ providing the larger contribution and $\ell_{\mathrm{IF}}$ providing an additional refinement.

\subsection{Effect of Interface-Focused Supervision}
A natural concern is whether our gains simply result from concentrating supervision on the binding interface, rather than from matching the inverse-folding and distogram distributions introduced by our energetic-consistency objective. Since the ESM3-ST reconstruction objective already includes a binned distance loss, we construct a baseline that up-weights this loss on interface residue pairs and sweep the weight from 1 to 16. As shown in Figure~\ref{fig:bw_control}, increasing the weight yields only marginal changes in Binding-lDDT, reaching at most 0.191 at a weight of 16---still far below \proposed~(0.3047). Interface-focused supervision alone therefore does not account for our gains, supporting our interpretation that matching both decoder distributions provides a more effective interface-sensitive signal than the interface-weighted reconstruction baseline considered here.


\subsection{Effect of Representation-level Consistency}
\label{sec:coord_ablation}
Our relational consistency operates on encoder representations rather than 3D coordinates. A natural alternative enforces it directly on pairwise inter-residue distances, $\mathcal{L}_{\text{coord-rel}} = \frac{1}{N}\sum_{i,j} w_{ij}(d_{ij}(\mathbf{x}) - d_{ij}(\hat{\mathbf{x}}))^2$. As shown in Figure~\ref{fig:coord_rel}, this coordinate-level variant yields lower Binding-lDDT than our representation-level formulation. This is because it duplicates the pairwise-distance information already captured by the distogram term $\ell_{\mathrm{dist}}$, whereas the representation-level formulation supplies a complementary signal.

\begin{figure}[h]
  \centering
  \includegraphics[width=\columnwidth]{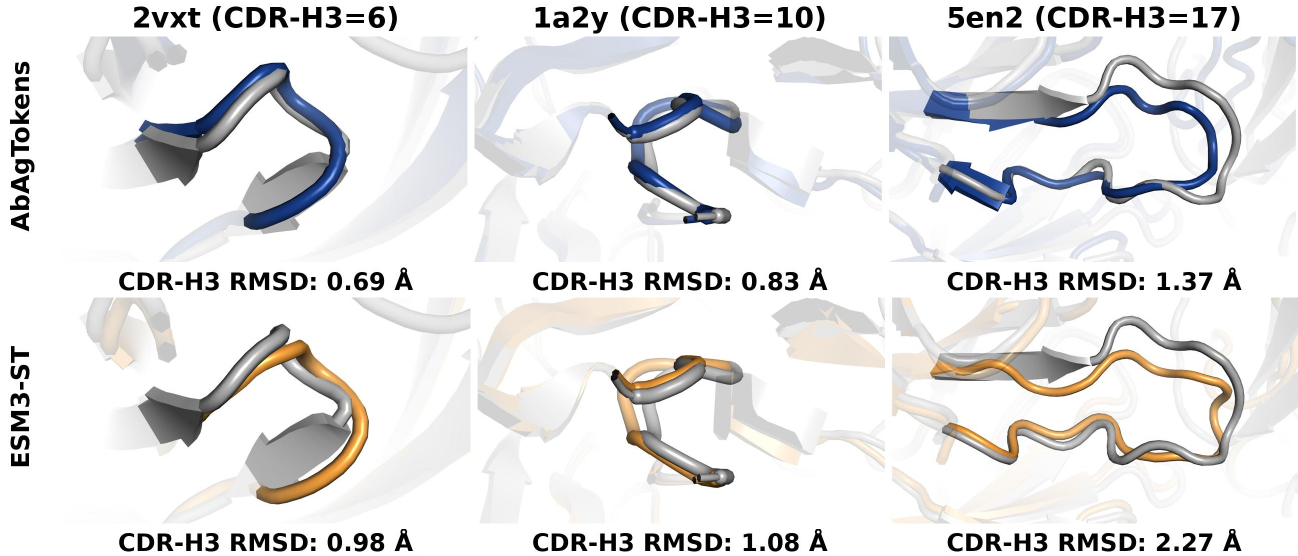}
  \caption{CDR-H3 loop reconstruction across a range of loop lengths (2vxt, 1a2y, 5en2). Each panel overlays a reconstruction (top: \proposed, blue; bottom: standard fine-tuned ESM3-ST, orange) on the native structure (grey), with CDR-H3 backbone RMSD reported below. 
  }
  \label{fig:casestudy}
\end{figure}

\subsection{Qualitative Analysis}
Figure~\ref{fig:casestudy} presents a case study of CDR-H3 reconstruction
for loops of length 6 (2vxt), 10 (1a2y), and 17 (5en2), since loop length
is closely tied to reconstruction difficulty. For the short loop, both
methods capture the overall shape, though AbAgTokens traces the turn more
tightly (0.69 vs 0.98~\AA); for the medium loop, standard fine-tuning
drifts along the middle whereas AbAgTokens stays close to the native trace
(0.83 vs 1.08~\AA); and for the long loop, it collapses the extended arch
inward while AbAgTokens preserves it (1.37 vs 2.27~\AA). AbAgTokens thus
achieves lower RMSD in all three, with the margin widening as loops grow
longer. Very long, flexible loops remain difficult, which we view as a
limitation and a direction for future work.


\begin{table}[t]
\centering
\caption{
Binding affinity prediction on AbBiBench. For each held-out complex we report the Spearman rank correlation between predicted and measured $-\log K_d$ across its sequence variants (variant counts in parentheses).
}
\label{tab:affinity}
\resizebox{0.95\linewidth}{!}{%
\begin{tabular}{lccccc}
\toprule
\multirow{2}{*}{\textbf{Held-out complex}}
& \multirow{2}{*}{\textbf{Seq. only}}
& \multicolumn{2}{c}{\textbf{ESM3-ST tokens}}
& \multicolumn{2}{c}{\textbf{AminoAseed tokens}} \\
\cmidrule(lr){3-4}
\cmidrule(lr){5-6}
&
& \textbf{Standard FT}
& \textbf{+ Ours}
& \textbf{Standard FT}
& \textbf{+ Ours} \\
\midrule
1mhp\_LC (69)
& $-0.147$
& $-0.016$
& $-0.095$
& $-0.263$
& $-0.324$ \\

1n8z (419)
& 0.066
& $-0.057$
& $-0.034$
& 0.039
& 0.074 \\

3gbn\_h9 (1,842)
& 0.488
& 0.430
& 0.459
& 0.319
& 0.377 \\

3gbn\_h1 (1,887)
& 0.078
& 0.419
& 0.510
& 0.332
& 0.347 \\

4fqi\_h1 (65,094)
& 0.209
& 0.015
& 0.146
& 0.238
& 0.524 \\

4fqi\_h3 (65,535)
& 0.044
& $-0.008$
& 0.132
& 0.241
& 0.210 \\
\midrule

\textbf{Average}
& 0.123
& 0.131
& \textbf{0.186}
& 0.151
& \textbf{0.201} \\

\bottomrule
\end{tabular}%
}
\end{table}


\begin{table}[t]
\centering
\caption{
Amino acid recovery (AAR) of ESM2 conditioned on structure tokens from different tokenizers.
}
\label{tab:aar}
\resizebox{0.9\linewidth}{!}{
\begin{tabular}{lccc}
\toprule
\textbf{ESM2 input} 
& \textbf{CDR} 
& \textbf{Epitope} 
& \textbf{Framework} \\
\midrule
Sequence only
& 0.6544 & 0.3753 & 0.6918 \\
Sequence + Finetuned-AminoAseed tokens
& 0.6387 & 0.3446 & 0.6783 \\
Sequence + Finetuned-ESM3-ST tokens
& 0.6648 & 0.3798 & 0.6990 \\
Sequence + \proposed~tokens
& \textbf{0.6829} & \textbf{0.3968} & \textbf{0.7039} \\
\bottomrule
\end{tabular}
}
\end{table}

\subsection{Downstream Validation}
\label{sec:downstream}
While the preceding sections demonstrate that \proposed~accurately reconstructs Ab--Ag complex structures, an important question remains: do the resulting tokens carry information that is useful beyond reconstruction? We examine this from two angles--- 1) whether the tokens encode binding-relevant signal, and 2) whether that signal can be exploited by existing sequence models.

\smallskip
\noindent \textbf{1) Binding affinity prediction.}
We first examine whether the tokens retain information associated with affinity variation. We use the Ab--Ag complexes curated in AbBiBench~\cite{abbibench}, restricting our evaluation to those with $-\log K_d$ affinity labels so that the target quantity is consistent across complexes. Within each complex, these labels correspond to the binding affinities of many sequence variants of a shared structure.
For the sequence-only baseline, we featurize each variant by its amino acid composition (the count of each residue type). 
For the structure-token settings, since all variants of a complex share the same structure, we pair each residue's amino acid with its structure token---i.e., $(\text{amino acid}, \text{structure token})$ at each position---so that the tokens inform prediction through their interaction with the mutated sequence.
We fit a ridge regression probe and evaluate leave-one-complex-out, reporting the Spearman correlation between predicted and measured affinities on each held-out complex.
As shown in Table~\ref{tab:affinity}, augmenting the sequence features with \proposed~tokens improves over the corresponding fine-tuned tokenizer on both backbones (ESM3-ST and AminoAseed), and achieves the highest average correlation overall.
Since the two settings differ only in whether our consistency objectives are applied, this indicates that the additional binding-relevant signal is introduced by the proposed objectives rather than by structural conditioning alone. 
Since $-\log K_d$ relates to binding affinity, these results provide preliminary evidence that our objectives help tokens retain affinity-relevant information, though they do not directly validate the decoder logits as physical energy estimators.


\smallskip
\noindent \textbf{2) Integration with protein language models.}
We further evaluate whether the learned structure tokens can serve as transferable representations for downstream protein sequence modeling. To this end, we use ESM2 as a common downstream backbone and examine whether conditioning it on structure tokens improves masked amino acid prediction.
For each complex, structure tokens are mapped to learnable embeddings and added to the amino acid embeddings before being fed into ESM2, which is fine-tuned with LoRA under a masked language modeling objective.
We compare four settings: sequence-only ESM2 without structure tokens, ESM2 conditioned on tokens from Finetuned-AminoAseed, ESM2 conditioned on tokens from Finetuned-ESM3-ST, and ESM2 conditioned on \proposed~tokens. All settings use the same ESM2 initialization, data splits, masking strategy, optimization settings, and number of trainable parameters, differing only in the structure-token input. We evaluate amino acid recovery (AAR) separately over the CDR, epitope, and antibody framework regions.

As reported in Table~\ref{tab:aar}, conditioning on \proposed~tokens achieves the highest AAR across all three regions. The improvement is most pronounced at the CDR and epitope, which are directly involved in antibody--antigen recognition, while the gain in the framework region is comparatively modest. These results indicate that the proposed tokens capture binding-relevant structural information that can be effectively exploited by an existing protein language model.

\section{Conclusion and Limitations}
\label{sec:conclusion}
In this paper, we propose \proposed, a structure tokenizer specialized for antibody--antigen (Ab--Ag) complexes. Motivated by the observation that existing tokenizers such as ESM3-ST struggle to reconstruct inter-chain geometry---particularly at binding interfaces---we introduce structure-induced energetic consistency and representation-level relational consistency. The former aligns inverse-folding and distogram distributions between the original and reconstructed token paths, using a free-energy decomposition as theoretical motivation. 
Experiments show that \proposed~substantially improves Binding-lDDT and DockQ while reducing I-RMSD at a small cost in overall lDDT, and that the resulting tokens carry binding-relevant information that transfers to downstream affinity prediction and antibody modeling.

However, several limitations remain. 1) Our energetic consistency relies on inverse-folding and distogram distributions as learned, energy-inspired signals rather than calibrated physical estimators, providing an interface-focused approximation rather than an exact decomposition of binding free energy. 2) While our probing confirms that the tokens carry binding-relevant signal, fully exploiting it will require language models designed to consume binding-aware tokens for tasks such as de novo antibody design---the most promising direction going forward.

\section*{Acknowledgments}
This work was supported by the National Research Foundation of Korea (NRF) grant funded by the Korea government (MSIT) (RS-2024-00335098), and by the Institute of Information \& Communications Technology Planning \& Evaluation (IITP) grant funded by the Korea government (MSIT) (RS-2025-02304967, AI Star Fellowship (KAIST)).


\bibliography{aaai2027}


\clearpage
\appendix

\section{Detailed Derivation of the Structural-Prior Term}
\label{app:derivation}

In Section~\ref{sec:sc}, the structure-induced energy difference is decomposed into two terms (Eq.~\eqref{equ:energy}): a sequence-likelihood term, modeled by inverse folding logits, and a structural-prior term $-\log[p_\theta(x')/p_\theta(x)]$, modeled by distogram logits.
Here we detail the derivation connecting the structural prior $p_\theta(x)$ to the distogram head, which the main text summarizes only briefly.

\paragraph{From structural prior to pairwise distances.}
The structural prior $p_\theta(x)$ is independent of the amino acid sequence and is therefore fully determined by the geometry of the structure. Any backbone structure $x$ can be equivalently represented by the set of pairwise inter-residue distances $\{d_{ij}\}$ it induces, so we may write the prior as a joint distribution over these distances:
\begin{equation}
p_\theta(x) \;\equiv\; p_\theta(\{d_{ij}\}).
\end{equation}

\paragraph{Factorization into pairwise marginals.}
The joint distribution over all pairwise distances is intractable, as the distances are not mutually independent. Following the mean-field factorization that underlies knowledge-based statistical potentials~\cite{sippl1990calculation,zhou2002distance}, we approximate the joint by a product of pairwise marginals:
\begin{equation}
p_\theta(x) \;\approx\; \prod_{i,j} p(d_{ij} \given x).
\end{equation}
Taking the logarithm turns this product into a sum,
\begin{equation}
\log p_\theta(x) \;\approx\; \sum_{i,j} \log p(d_{ij} \given x),
\end{equation}
where each marginal $p(d_{ij}\given x)$ is exactly the binned distance distribution produced by the distogram head, parameterized by the pair-level logits $\psi_{ij}(x)$.

\paragraph{Boltzmann inversion to a potential of mean force.}
By the standard Boltzmann-inversion argument, a distance distribution and an effective interaction potential are related through
\begin{equation}
p(d_{ij}\given x) \;\propto\; \exp\!\big(-W(d_{ij}) / k_B T\big),
\end{equation}
which inverts to
\begin{equation}
W(d_{ij}) = -k_B T \log p(d_{ij}\given x) + \text{const},
\end{equation}
where $W(d_{ij})$ is the pairwise potential of mean force between residues $i$ and $j$. Substituting into the previous expression, the log structural prior becomes a sum of pairwise interaction free energies:
\begin{equation}
\log p_\theta(x) \;\approx\; -\frac{1}{k_B T}\sum_{i,j} W(d_{ij}) + \text{const}.
\end{equation}

\paragraph{Interpretation of the consistency term.}
Consequently, the structural-prior term of Eq.~\eqref{equ:energy} measures the change in total pairwise interaction free energy between the original structure $x$ and its reconstruction $\hat{x}$:
\begin{equation}
-\log \frac{p_\theta(\hat{x})}{p_\theta(x)}
\;\approx\;
\frac{1}{k_B T}\left(\sum_{i,j} W(\hat{d}_{ij}) - \sum_{i,j} W(d_{ij})\right).
\end{equation}
Enforcing consistency between the distogram distributions of $x$ and $\hat{x}$---as done by $\ell_{\mathrm{dist}}$---therefore preserves these pairwise interaction free energies across reconstruction. As with the inverse folding term, this factorization and the identification of distogram logits with $\log p(d_{ij})$ are approximations; we thus treat the resulting objective as a tractable heuristic motivated by, rather than a strict realization of, the free-energy formulation.

\section{Implementation Details}
\label{app:impl}

Our tokenizer is built on the ESM3 structure tokenizer~\cite{esm3}, a VQ-VAE that encodes each residue's local neighborhood into a discrete token and reconstructs 3D structure through a Transformer decoder. Our consistency objectives reuse three output heads attached to the decoder---the structure head, the distogram head, and the inverse folding head---all of which are part of the original ESM3-ST reconstruction objective. We describe each below; the structure head produces the reconstructed coordinates $\hat{x}$, while the distogram and inverse folding heads produce the logits $\psi$ and $\phi$ used in our energetic consistency loss (Section~\ref{sec:sc}).

\subsection{Structure Head}
\label{app:structure_head}
The structure head $\rho$ converts the per-residue hidden features produced by the decoder $g$ into 3D backbone coordinates, following the design of ESM3-ST~\cite{esm3}. Let $u_i = g(c_q)_i \in \mathbb{R}^{d}$ denote the decoder hidden feature for residue $i$. The head first processes $u_i$ through a feed-forward block (Linear, GELU, LayerNorm) and a final linear layer that outputs, for each residue, a translation vector $\vec{t}_i \in \mathbb{R}^3$ and two direction vectors $\vec{x}_i, \vec{y}_i \in \mathbb{R}^3$ (it additionally predicts sine/cosine components of up to seven side-chain torsion angles, which we do not use):
\begin{equation}
[\vec{t}_i, \vec{x}_i, \vec{y}_i, \dots] = \mathrm{Linear}(\mathrm{FFN}(u_i)).
\end{equation}

The two direction vectors are converted into a rotation matrix via Gram--Schmidt orthogonalization, yielding a continuous 6D rotation representation~\cite{zhou2019continuity} that avoids the discontinuities of quaternion or Euler-angle parameterizations and improves training stability. Concretely, the orthonormal rotation basis is constructed as
\begin{equation}
\mathbf{e}_1 = \frac{\vec{x}_i}{\lVert \vec{x}_i \rVert}, \quad
\mathbf{e}_2 = \frac{\vec{y}_i - (\mathbf{e}_1 \cdot \vec{y}_i)\,\mathbf{e}_1}{\lVert \vec{y}_i - (\mathbf{e}_1 \cdot \vec{y}_i)\,\mathbf{e}_1 \rVert}, \quad
\mathbf{e}_3 = \mathbf{e}_1 \times \mathbf{e}_2,
\end{equation}
giving the rotation matrix $R_i = [\mathbf{e}_1\; \mathbf{e}_2\; \mathbf{e}_3] \in SO(3)$. Together with the translation, this defines an SE(3) rigid frame $T_i = (R_i, \vec{t}_i)$ per residue.

Finally, the reconstructed backbone coordinates are obtained by placing a canonical local backbone template $\mathbf{r}_{\mathrm{bb}}$ (the reference positions of the N, C$\alpha$, and C atoms) into each residue's frame:
\begin{equation}
\hat{x}_i = T_i \cdot \mathbf{r}_{\mathrm{bb}} = R_i \,\mathbf{r}_{\mathrm{bb}} + \vec{t}_i.
\end{equation}
This frame-based construction mirrors the AlphaFold2 structure module~\cite{AF2}, differing mainly in the 6D rotation representation. We reuse this head without modification.

\subsection{Distogram Head}
\label{app:distogram_head}
The distogram head $\psi$ produces, for each residue pair $(i,j)$, a categorical distribution over binned inter-residue distances. Following ESM3-ST~\cite{esm3}, the decoder representation $g(c_q) \in \mathbb{R}^{L \times d}$ is passed through a pairwise projection head to obtain pairwise logits $\psi_{ij}(g(c_q)) \in \mathbb{R}^{K_{\mathrm{bin}}}$, where the $\mathrm{C}\beta$--$\mathrm{C}\beta$ distance is discretized into $K_{\mathrm{bin}} = 64$ bins spanning $0$ to approximately $22$~\AA. In the original tokenizer, this head is supervised by a binned-distance classification loss (cross-entropy against ground-truth binned distances) to stabilize early training. In our framework, we instead enforce consistency between $\mathrm{softmax}(\psi_{ij}(g(c_q)))$ and $\mathrm{softmax}(\psi_{ij}(g(c_{\tilde{q}})))$ over the original and reconstructed structures, as this head parameterizes the structural prior $p_\theta(x) \approx \prod_{i,j} p(d_{ij} \mid x)$ (Section~\ref{sec:sc} and Appendix~\ref{app:derivation}).

\subsection{Inverse Folding Head}
\label{app:if_head}
The inverse folding head $\phi$ predicts, for each residue $i$, a categorical distribution over the $20$ amino acid types from the decoder representation $g(c_q)$, i.e., $\phi_i(g(c_q)) \in \mathbb{R}^{20}$. Following ESM3-ST~\cite{esm3}, it is implemented as a regression head and is originally supervised by an inverse folding token-prediction loss (cross-entropy between predicted and ground-truth residues), which encourages the learned tokens to retain sequence-relevant information. In our framework, this head parameterizes the structure-conditioned sequence likelihood $p_\theta(a \mid x)$, and we enforce consistency between $\mathrm{softmax}(\phi_i(g(c_q)))$ and $\mathrm{softmax}(\phi_i(g(c_{\tilde{q}})))$ over the binding interface residues (Section~\ref{sec:sc}).

\section{Training Procedure}
\label{app:algorithm}
The overall training procedure for the proposed \proposed{} framework is summarized in Algorithm~\ref{alg:abtokens}.
\begin{algorithm*}[t]
\small
\caption{Training step of \proposed}
\label{alg:abtokens}
\begin{algorithmic}[1]
\State \textbf{Input:} Ab--Ag complex $x$, sequence $a$
\State \textbf{Precomputed (from native $x$):} interface residues $B$, inter-chain contact pairs $P$
\State \textbf{Hyperparameters:} $\alpha, \lambda_{SC}, \lambda_{RC}, \lambda_{IF}$
\State \textbf{Models:} encoder $f$, decoder $g$, structure head $\rho$, codebook $C$, IF head $\phi$, distogram head $\psi$
\Procedure{TrainingStep}{$x, a, B, P$}
    \State \textcolor{orange}{\textit{// 1. Tokenization and reconstruction}}
    \State $h = f(x)$
    \State $q_i = \arg\min_{k} \|h_i - c_k\|_2^2$ \Comment{Eq.~\eqref{eq1}}
    \State $\hat{x} = \rho(g(c_q))$
    \State $\tilde{h} = f(\hat{x}),\quad \tilde{q}_i = \arg\min_{k} \|\tilde{h}_i - c_k\|_2^2$ \Comment{re-encode}
    \State \textcolor{orange}{\textit{// 2. Standard VQ-VAE objective}}
    \State $\mathcal{L}_{VQ} = \|\mathrm{sg}[h]-c_q\|_2^2 + \alpha\|h-\mathrm{sg}[c_q]\|_2^2 + \mathcal{L}_{recon}$ \Comment{Eq.~\eqref{eq:vq_objective}}
    \State \textcolor{orange}{\textit{// 3. Structure-induced energetic consistency}}
    \State $u = g(c_q),\quad \tilde{u} = g(c_{\tilde{q}})$
    \State $\ell_{IF} = \frac{1}{|B|}\sum_{i\in B}\mathrm{KL}(\mathrm{softmax}\,\phi_i(u)\,\|\,\mathrm{softmax}\,\phi_i(\tilde{u}))$ \Comment{Eq.~\eqref{eq:if_consistency}}
    \State $\ell_{dist} = \frac{1}{|P|}\sum_{(i,j)\in P}\mathrm{KL}(\mathrm{softmax}\,\psi_{ij}(u)\,\|\,\mathrm{softmax}\,\psi_{ij}(\tilde{u}))$ \Comment{Eq.~\eqref{equ:distogram}}
    \State $\mathcal{L}_{SC} = \lambda_{IF}\ell_{IF} + \ell_{dist}$ \Comment{Eq.~\eqref{eq:sc_objective}}
    \State \textcolor{orange}{\textit{// 4. Representation-level relational consistency}}
    \State $z = \text{Norm}(h),\quad \tilde{z} = \text{Norm}(\tilde{h})$
    \State $S = zz^\top,\quad \tilde{S} = \tilde{z}\tilde{z}^\top$ \Comment{Eq.~\eqref{eq:representation_similarity}}
    \State $\mathcal{L}_{RC} = \frac{1}{N}\sum_{i,j} w_{ij}(S_{ij}-\tilde{S}_{ij})^2,\quad w_{ij}=1-l_{ij}$ \Comment{Eq.~\eqref{eq:relational_consistency}}
    \State \textcolor{orange}{\textit{// 5. Total objective}}
    \State $\mathcal{L} = \mathcal{L}_{VQ} + \lambda_{SC}\mathcal{L}_{SC} + \lambda_{RC}\mathcal{L}_{RC}$ \Comment{Eq.~\eqref{eq:total_objective}}
    \State \textbf{return} $\mathcal{L}$
\EndProcedure
\end{algorithmic}
\end{algorithm*}

\section{Experimental Details}
\label{app:details}
\subsection{Dataset Construction and Splitting}
\paragraph{Structural Antibody Database (SAbDab).}
SAbDab~\cite{sabdab} is a continuously updated database of antibody structures curated from the PDB, providing antibody--antigen complexes renumbered under the IMGT scheme~\cite{imgt} for consistent identification of complementarity-determining regions (CDRs). We use it as our training source, downloading all available Ab--Ag complexes as of January 2025 and retaining only those that contain separate heavy, light, and antigen chains, so that intra-chain, inter-chain, and antibody--antigen relationships are all well-defined; structures with missing required chains or incomplete backbone coordinates are excluded. As described in the main text, the resulting complexes are clustered by CDRH3 sequence identity ($>40\%$) using MMseqs2~\cite{mmseqs2}, and any cluster overlapping the RAbD test set is removed to prevent leakage. The remaining complexes are randomly split into training and validation sets in a $9{:}1$ ratio, yielding $3{,}640$ training and $405$ validation complexes.

\paragraph{Rosetta Antibody Design (RAbD).}
RAbD~\cite{rabd} is a benchmark of 60 structurally diverse, non-redundant antibody--antigen complexes originally curated for antibody design evaluation, spanning a range of antigen types and CDR conformations. We use it as a held-out test set, evaluating on the 57 complexes that contain separate heavy, light, and antigen chains. We exclude 2ghw, 3h3b, and 3uzq because they lack at least one of the required chain types, for example due to the use of a single-chain variable fragment without a separate light chain. By construction of the CDRH3-based split, these complexes share no cluster with our training data.

\paragraph{AbBiBench.}
We restrict our evaluation to the complexes whose affinities are reported as $-\log K_d$ values, derived from measured dissociation constants. Unlike enrichment-based measurements available for other complexes, $-\log K_d$ is directly related to the binding free energy ($\Delta G = RT \ln K_d$), making it the appropriate target for evaluating whether our tokens capture binding energetics. Table~\ref{tab:abbibench} summarizes the full benchmark and our selection.

\subsection{Compared Methods and Controlled Evaluation}
\label{app:baseline_details}

A broad range of protein structure tokenization methods has been
trained on large collections of Protein Data Bank structures.
However, the exact overlap between these pretraining corpora and the
RAbD benchmark is generally difficult to verify. Direct comparison
among publicly released pretrained checkpoints may therefore be
affected by unknown pretraining overlap.

For this reason, our primary evaluation is a controlled comparison
within each tokenizer backbone. We use ESM3-ST~\cite{esm3} and
AminoAseed~\cite{aminoaseed}, both of which provide implementations
that support fine-tuning on custom structure datasets. For each
backbone, we compare the following settings:

\begin{itemize}
    \item \textbf{Pretrained:} the publicly released pretrained
    tokenizer, included only as a reference for the behavior of a
    general-purpose tokenizer before Ab--Ag-specific fine-tuning;

    \item \textbf{Standard FT:} fine-tuning on the same Ab--Ag
    training set using the original tokenizer objective;

    \item \textbf{+ Ours:} fine-tuning from the same pretrained
    checkpoint using the same data, optimizer, learning-rate schedule,
    number of optimization steps, and reconstruction objective as
    Standard FT, with the addition of
    $\mathcal{L}_{\mathrm{SC}}$ and
    $\mathcal{L}_{\mathrm{RC}}$.
\end{itemize}

Thus, the controlled comparison between Standard FT and + Ours
isolates the contribution of the proposed consistency objectives. The
pretrained rows are not used as evidence that one tokenizer
architecture is superior to another, because exact pretraining overlap
with RAbD cannot always be verified.

We do not include additional pretrained tokenizers for which either
the training data or a controlled fine-tuning implementation is
unavailable. This restriction reduces the number of baselines but
avoids potentially confounded comparisons caused by unknown
pretraining overlap.

\subsection{Evaluation Metrics}
\label{app:metric_details}

We use the local Distance Difference Test
(lDDT)~\cite{lddt} as the primary reconstruction metric. lDDT measures
the agreement between inter-residue distances in the reconstructed and
reference structures without requiring global superposition. For each
residue pair, it evaluates whether the distance deviation falls below
a set of tolerance thresholds and averages the resulting scores.

We report three variants of lDDT:

\begin{itemize}
    \item \textbf{Overall-lDDT:} computed over all eligible residue
    pairs in the complex. Because intra-chain pairs are substantially
    more numerous than inter-chain pairs, this metric is dominated by
    within-chain reconstruction quality. We use the standard
    $15$~\AA{} inclusion radius.

    \item \textbf{Inter-lDDT:} computed only over residue pairs from
    different chains, including heavy--light, heavy--antigen, and
    light--antigen pairs. We use a $10$~\AA{} inclusion radius.

    \item \textbf{Binding-lDDT:} computed over residues belonging to
    the binding-interface set $B$ defined in
    Section~\ref{sec:sc}. We use a $10$~\AA{} inclusion radius.
\end{itemize}

To complement the superposition-free lDDT metrics, we additionally
report interface RMSD (I-RMSD) and DockQ~\cite{dockq}.

\textbf{I-RMSD} is computed over the backbone atoms of the interface
residues after superposition on the receptor. It directly measures the
geometric displacement of the reconstructed binding interface from
the native complex. Lower values indicate more accurate interface
reconstruction.

\textbf{DockQ} is a continuous score in $[0,1]$ that combines the
fraction of native contacts, ligand RMSD, and I-RMSD. Following the
evaluation protocol of dyMEAN~\cite{dymean}, we compute DockQ for the
docking pose between the antibody and the antigen epitope. Higher
values indicate better preservation of the native binding pose.

Although I-RMSD and DockQ depend on structural superposition and may
therefore be sensitive to alignment choices, they are standard metrics
for protein--protein docking and provide a complementary assessment of
binding-pose preservation.

\subsection{Binding Interface Definition}
We define the binding interface residue set $B$ used in the energetic consistency objectives (Section~\ref{sec:sc}) and in the Binding-lDDT metric (Section~\ref{sec:experiments}). A residue is included in $B$ if any of its heavy atoms lies within $10$~\AA{} of any heavy atom of a residue on the opposing partner, where the antibody (heavy and light chains) and the antigen are treated as the two interacting partners. The same definition is used consistently for training and evaluation.


\begin{table*}[t]
\centering
\small
\caption{Full hyperparameter settings. Loss weights were selected on the validation set over the listed search ranges; all other values follow ESM3-ST defaults and were not tuned.}
\label{tab:hparams}
\begin{tabular}{llc}
\toprule
& Hyperparameter & Value \\
\midrule
\multirow{4}{*}{Loss}
& $\lambda_{\mathrm{RC}}$ & $1.0$ \\
& $\lambda_{\mathrm{SC}}$ & $0.5$ \quad {\scriptsize (search: $\{0.5,1,2\}$)} \\
& $\lambda_{\mathrm{IF}}$ & $0.25$ \quad {\scriptsize (search: $\{0.25,0.5,1\}$)} \\
& Consistency loss warm-up steps & $10{,}000$ \\
\midrule
\multirow{6}{*}{Optimization}
& Optimizer & AdamW \\
& Weight decay & $0.01$ \\
& LR scheduler & Cosine \\
& Learning rate & $0.0001$ \\
& Total steps & $20{,}000$ \\
& Batch size & $2$ \\
\midrule
\multirow{2}{*}{Tokenizer}
& Codebook size $K$ & $512$ \\
& Commitment weight $\alpha$ & $0.25$ \\
\midrule
\multirow{3}{*}{Interface / metric}
& Interface threshold & $10$~\AA \\
& Inter/Binding-lDDT radius & $10$~\AA \\
& Overall lDDT radius & $15$~\AA \\
\bottomrule
\end{tabular}
\end{table*}

\subsection{Hyperparameter Selection}
Table~\ref{tab:hparams} lists all hyperparameter settings. Rather than an exhaustive grid search, we tuned the loss weights sequentially on the validation set. We fix the relational-consistency weight $\lambda_{\mathrm{RC}} = 1$ and tune the two weights governing the energetic consistency: we first select the overall weight $\lambda_{\mathrm{SC}}$ of $\mathcal{L}_{\mathrm{SC}}$, and then, with $\lambda_{\mathrm{SC}}$ fixed, select the weight $\lambda_{\mathrm{IF}}$ that balances the two terms within $\mathcal{L}_{\mathrm{SC}}$. Selection is based on validation Binding-lDDT, subject to the overall lDDT not degrading substantially. This coordinate-wise procedure is not exhaustive, and further tuning may yield additional gains.
Their sensitivity is analyzed in Appendix~\ref{app:sensitivity}. This coordinate-wise procedure is not exhaustive, and further tuning may yield additional gains. 
All remaining settings were fixed a priori and not tuned. We adopt the learning rate ($1\times10^{-4}$) and tokenizer configuration (codebook size $512$, commitment weight $0.25$) from the official AminoAseed implementation~\cite{aminoaseed}, which also provides the ESM3-ST reproduction we build on. 
The consistency losses are activated only after the first $10{,}000$ steps to first stabilize the base reconstruction.

\begin{table}[h]
\centering
\small
\caption{Training cost of \proposed~compared to standard fine-tuning on a single NVIDIA RTX A6000.}
\label{tab:overhead}
\begin{tabular}{lccc}
\toprule
& Standard FT & \proposed & Ratio \\
\midrule
Step time (s)              & 1.42 & 2.37 & $1.67\times$ \\
Peak memory (GB)           & 24.4 & 41.1 & $1.68\times$ \\
Total time (h)             & 7.9  & 10.5 & $1.34\times$ \\
\bottomrule
\end{tabular}
\end{table}

\subsection{Computing Environment and Reproducibility}
All experiments were conducted on a single NVIDIA RTX A6000 GPU with CUDA 12.1, using PyTorch 2.2.2 on Rocky Linux 8.5. We report results averaged over three different seeds (1234, 1235, and 1236). Code to reproduce all experiments is provided as supplementary material.

Our consistency objectives require re-encoding the reconstructed structure and computing logits from the decoder heads, which increases training cost over standard fine-tuning. As shown in Table~\ref{tab:overhead}, the per-step time and peak memory rise by $1.67\times$ and $1.68\times$ once the consistency losses are active. Because these losses are disabled during the first $10{,}000$ warm-up steps, the total training time increases only by $1.34\times$ over the full $20{,}000$-step schedule. This overhead is incurred only during training; at inference, tokenization uses the base tokenizer's forward pass and is therefore unchanged.

\begin{table*}[t]
\centering
\small
\caption{The 14 antibody--antigen complexes in AbBiBench. We evaluate on the six with $-\log K_d$ affinity labels and experimentally determined structures (marked $\checkmark$); complexes measured by enrichment or relying on predicted structures are excluded.}
\label{tab:abbibench}
\resizebox{\columnwidth}{!}{%
\begin{tabular}{lllrccc}
\toprule
ID & Antibody & Antigen & \# Var. & Metric & Structure & Used \\
\midrule
4fqi\_h1  & CR9114 & Influenza (H1N1) & 65{,}094 & $-\log K_d$ & Experimental & \checkmark \\
4fqi\_h3  & CR9114 & Influenza (H3N2) & 65{,}535 & $-\log K_d$ & Experimental & \checkmark \\
3gbn\_h1  & CR6261 & Influenza (H1N1) & 1{,}887  & $-\log K_d$ & Experimental & \checkmark \\
3gbn\_h9  & CR6261 & Influenza (H9N2) & 1{,}842  & $-\log K_d$ & Experimental & \checkmark \\
1n8z      & Trastuzumab & HER2         & 419     & $-\log K_d$ & Experimental & \checkmark \\
1mhp      & AQC2   & Integrin-$\alpha$-1 & 69   & $-\log K_d$ & Experimental & \checkmark \\
\midrule
aayl49    & AAYL49 & Spike HR2 & 4{,}312  & $-\log K_d$ & Predicted & \\
aayl49\_ML & AAYL49 ML & Spike HR2 & 8{,}953 & $-\log K_d$ & Predicted & \\
aayl50    & AAYL50 & Spike HR2 & 11{,}473 & $-\log K_d$ & Predicted & \\
aayl51    & AAYL51 & Spike HR2 & 4{,}320  & $-\log K_d$ & Predicted & \\
aayl52    & AAYL52 & Spike HR2 & 13{,}324 & $-\log K_d$ & Predicted & \\
2fjg      & G6.31  & VEGF & 2{,}223 & Enrichment & Experimental & \\
1mlc      & D44.1  & Lysozyme & 1{,}229 & Enrichment & Experimental & \\
5a12\_ang2 & 5A12  & Ang2 & 943 & Enrichment & Experimental & \\
\bottomrule
\end{tabular}%
}
\end{table*}


\subsection{Downstream Experimental Setup}

\subsubsection{Binding Affinity Prediction}
Using the six complexes described above, we assess whether our structure tokens carry binding-relevant information through a lightweight probing setup that predicts binding affinity from simple count-based features.
For the sequence-only baseline, we featurize each antibody variant by its amino acid composition: a $20$-dimensional vector in which each entry counts the occurrences of one of the $20$ standard amino acid types across the variant's sequence.
For the structure-token settings, all variants within a given complex share the same wild-type backbone and therefore the same structure tokens, so a plain structure-token histogram would be identical across variants and provide no signal beyond the sequence-only baseline. For the tokens to inform prediction, they must be coupled to the varying sequence. We therefore represent each residue position $i$ by the joint pair of its amino acid $a_i$ and its structure token $s_i$, and encode these pairs through feature hashing~\cite{weinberger2009feature}. Each pair is mapped to a bucket
\begin{equation}
b_i = \left(100003 \cdot a_i + 7919 \cdot s_i\right) \bmod H,
\end{equation}
where $H = 4096$ is the number of hash buckets. We accumulate a histogram over the $H$ buckets across all residue positions, normalized by sequence length. This hashed histogram is concatenated with the $20$-dimensional amino acid composition, giving a final feature of dimension $20 + H = 4116$. Feature hashing keeps the joint $(a_i, s_i)$ encoding at a fixed, compact dimensionality---the two large prime multipliers spread distinct pairs across buckets to limit collisions---while capturing how each mutated residue sits within its structural context.

\subsubsection{Amino Acid Recovery}
We evaluate whether structure tokens improve residue-level recovery by fine-tuning a protein language model to predict masked residues, comparing recovery with and without structure tokens as input.

We fine-tune ESM2-35M (\texttt{esm2\_t12\_35M\_UR50D}) with LoRA (rank $r = 64$, scaling $\alpha = 128$) under a masked language modeling objective. We use CDR-aware masking, corrupting $40\%$ of CDR residues and $15\%$ of all other residues. The structure tokens are supplied as an additional input stream: a separate trainable embedding table maps each structure token to a vector of the model's hidden dimension, which is added element-wise to ESM2's residue embeddings before the transformer. This structure embedding is zero-initialized, so training begins exactly at the sequence-only ESM2 solution and structure is learned additively.
We report amino acid recovery separately for three regions---CDR, epitope, and framework---with CDR and framework identified by IMGT numbering, and the epitope defined as antigen residues within $10$~\AA{} of the antibody.

\begin{figure}[t]
  \centering
  \includegraphics[width=0.7\linewidth]{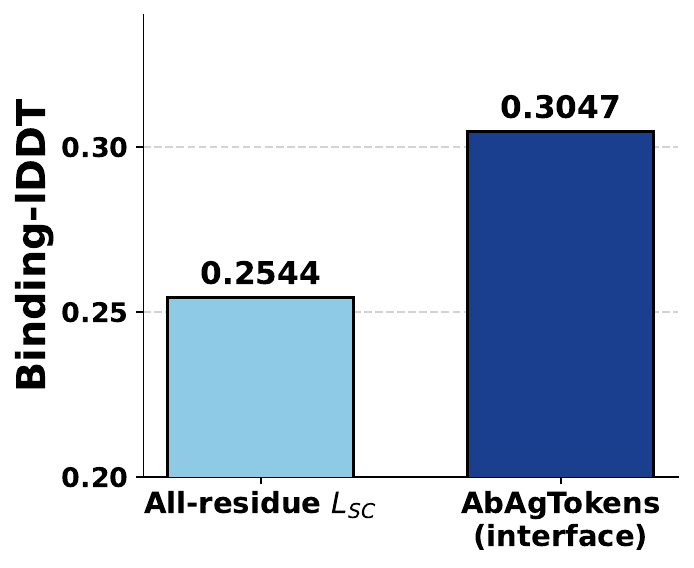}
  \caption{Binding-lDDT of interface-focused energetic consistency (\proposed) versus an all-residue variant that applies the same consistency over every residue.}
  \label{fig:allresidue}
\end{figure}

\section{Additional Results}

\subsection{Effect of Interface-Focused Energetic Consistency}
\label{app:allresidue}
Our structure-induced energetic consistency loss $\mathcal{L}_{\mathrm{SC}}$ is applied only to residues in the binding interface set $B$, reflecting our goal of preserving binding-relevant energetics. A natural question is whether applying this consistency more broadly---over all residue pairs rather than only interface ones---would further improve reconstruction at the interface. To test this, we compare our interface-restricted objective against an all-residue variant that enforces the same energetic consistency over every residue in the complex.

As shown in Figure~\ref{fig:allresidue}, the all-residue variant attains a Binding-lDDT of $0.2544$, substantially lower than the $0.3047$ achieved by our interface-focused formulation. Spreading the energetic consistency over all residues dilutes the learning signal across the many intra-chain pairs that the base reconstruction objective already models well, leaving less capacity to sharpen the comparatively few but functionally critical interface interactions. Restricting the objective to the binding interface thus concentrates the energetic signal where it matters most, and yields better interface reconstruction than applying it indiscriminately.

Beyond accuracy, the interface-focused formulation is also more efficient. Because the interface set $B$ contains only a small fraction of all residues, computing the energetic consistency over $B$ requires far fewer pairwise evaluations than the all-residue variant, reducing the additional cost incurred by the consistency objective. Interface-focused supervision is therefore favorable on both counts, supporting our design choice of coupling the energetic consistency to the binding interface rather than the entire complex.

\begin{figure}[h]
  \centering
  \includegraphics[width=0.7\linewidth]{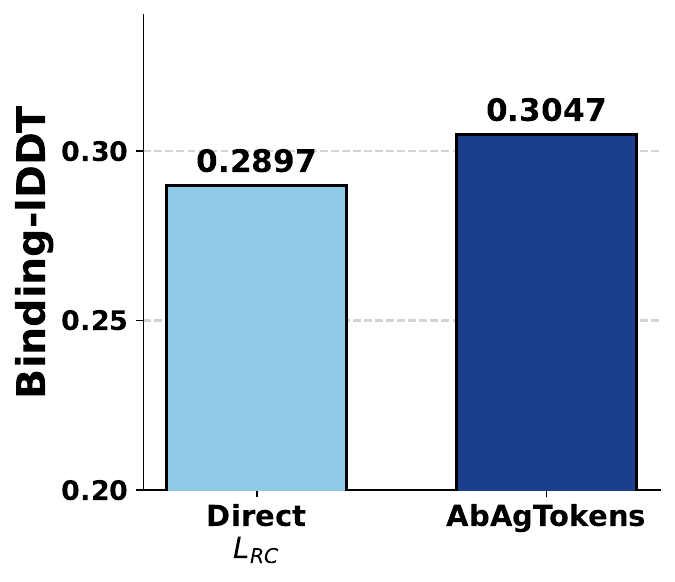}
\caption{Binding-lDDT of our relational consistency $\mathcal{L}_{\mathrm{RC}}$ (matching the pairwise similarities $S_{ij}$) versus a direct variant that aligns the representations themselves ($|h_i - \tilde{h}_i|$).}
  \label{fig:direct_rc}
\end{figure}

\subsection{Effect of Relational Consistency}
\label{app:direct_rc}
Our representation-level consistency $\mathcal{L}_{\mathrm{RC}}$ is defined on the pairwise similarity matrix between residue representations: it matches the similarity entries $S_{ij}$ and $\tilde{S}_{ij}$ computed from the original and reconstructed representations, rather than the representations themselves. A natural alternative is to enforce consistency directly on the representations, replacing $|S_{ij} - \tilde{S}_{ij}|$ with $|h_i - \tilde{h}_i|$ at each residue. To verify that the relational formulation is what matters, we compare our objective against this direct variant.

As shown in Figure~\ref{fig:direct_rc}, the direct variant attains a Binding-lDDT of $0.2897$, below the $0.3047$ obtained by our relational formulation. Matching representations directly over-constrains the reconstruction: it forces each $\tilde{h}_i$ to align with $h_i$ in absolute terms, whereas the pairwise similarities $S_{ij}$ that encode the relational geometry can be preserved without pinning down the representations themselves. By constraining the similarity structure rather than the raw representations, $\mathcal{L}_{\mathrm{RC}}$ preserves the relations that binding depends on while leaving the representations free to vary in ways that do not affect them. This confirms that the improvement comes from enforcing consistency on the pairwise relations, not merely from adding a representation-level consistency term.

\begin{figure}[t]
  \centering
  \includegraphics[width=0.7\linewidth]{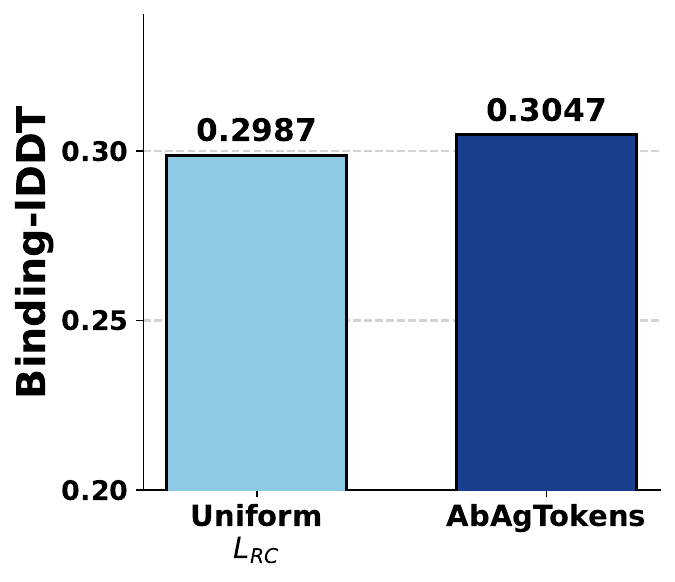}
  \caption{Binding-lDDT of our relational consistency $\mathcal{L}_{\mathrm{RC}}$ with error-based weighting versus a uniform variant ($w_{ij} = 1$).}
  \label{fig:uniform_rc}
\end{figure}

\subsection{Effect of Relation Weighting}
\label{app:uniform_rc}
Our relational consistency $\mathcal{L}_{\mathrm{RC}}$ weights each pairwise relation by a factor $w_{ij}$ derived from the reconstruction error, emphasizing the relations that are least well preserved. A natural question is how much of the objective's benefit comes from this error-based weighting, as opposed to enforcing relational consistency in the first place. To isolate this, we compare against a uniform variant that sets $w_{ij} = 1$ for all pairs, applying the relational consistency equally regardless of reconstruction error.

As shown in Figure~\ref{fig:uniform_rc}, the uniform variant attains a Binding-lDDT of $0.2987$, only marginally below the $0.3047$ obtained with error-based weighting. While weighting by reconstruction error does help, its effect is small: the bulk of the improvement is already realized by the uniform formulation. This indicates that the benefit of $\mathcal{L}_{\mathrm{RC}}$ stems primarily from preserving the relational structure itself, rather than from selectively correcting the poorly reconstructed relations. Error-based weighting offers a modest additional refinement on top of this core effect.

\begin{figure}[h]
  \centering
  \includegraphics[width=\linewidth]{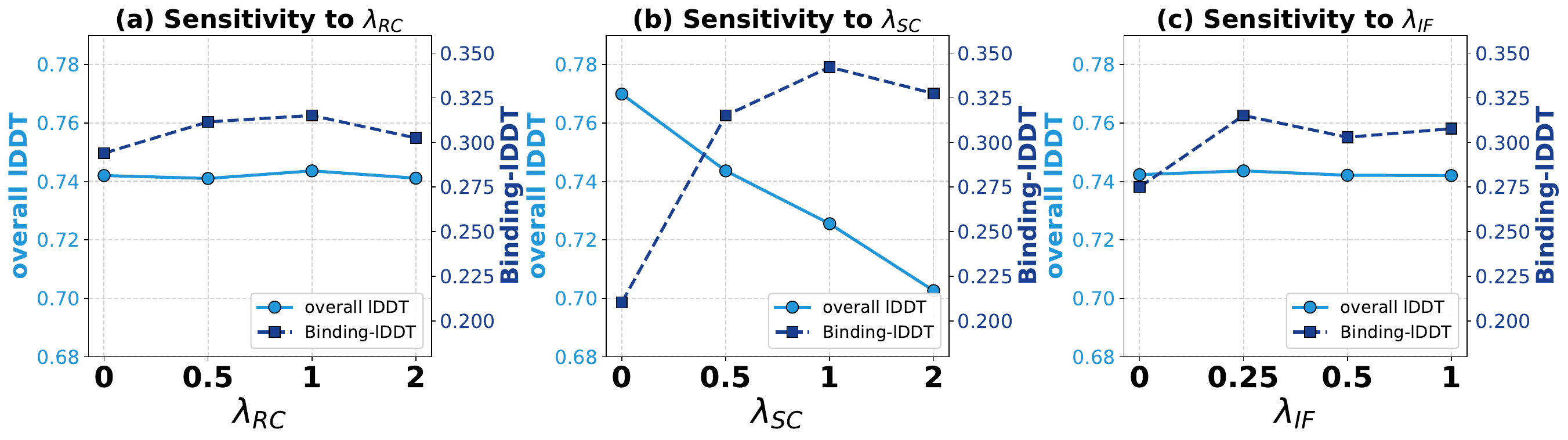}
    \caption{Sensitivity analysis on hyperparameters (a) $\lambda_{\mathrm{RC}}$, (b) $\lambda_{\mathrm{SC}}$, and (c) $\lambda_{\mathrm{IF}}$.
    }
    \label{fig:sensitivity}
\end{figure}

\subsection{Sensitivity Analysis}
\label{app:sensitivity}
We analyze the sensitivity of \proposed~to the three loss weights $\lambda_{\mathrm{RC}}$, $\lambda_{\mathrm{SC}}$, and $\lambda_{\mathrm{IF}}$, varying each while holding the other two fixed. Figure~\ref{fig:sensitivity} reports both Binding-lDDT and overall lDDT across the swept range.

For $\lambda_{\mathrm{RC}}$ (Figure~\ref{fig:sensitivity}a), Binding-lDDT forms a shallow peak around $\lambda_{\mathrm{RC}} = 1$ while overall lDDT stays nearly constant, indicating that relational consistency helps interface reconstruction but is not highly sensitive to its exact weight.

For $\lambda_{\mathrm{SC}}$ (Figure~\ref{fig:sensitivity}b), the effect is most pronounced. Disabling it ($\lambda_{\mathrm{SC}} = 0$) collapses Binding-lDDT, and increasing it sharply improves interface reconstruction. At the same time, overall lDDT decreases monotonically as $\lambda_{\mathrm{SC}}$ grows, reflecting the expected trade-off between interface and global reconstruction.

For $\lambda_{\mathrm{IF}}$ (Figure~\ref{fig:sensitivity}c), Binding-lDDT varies only mildly across the range while overall lDDT remains largely unaffected, indicating low sensitivity to this weight.

Overall, $\lambda_{\mathrm{SC}}$ is the primary weight controlling the interface--global trade-off, whereas performance is relatively robust to $\lambda_{\mathrm{RC}}$ and $\lambda_{\mathrm{IF}}$.

\begin{table*}[t]
\centering
\begin{minipage}[c]{0.70\textwidth}
  \centering
  \caption{
  Reconstruction performance on the stricter test set of $44$
  SAbDab complexes with unseen antigens and CDR-H3 clusters
  disjoint from the fine-tuning data.
  For each backbone, we compare standard fine-tuning with
  fine-tuning using our proposed consistency objectives.
  I-RMSD is reported in \AA.
  Bold indicates the better mean within each backbone.
  }
  \label{tab:strict_split}

  \resizebox{\linewidth}{!}{%
  \begin{tabular}{llccccc}
  \toprule
  \textbf{Backbone}
  & \textbf{Training}
  & \textbf{Inter-lDDT} $\uparrow$
  & \textbf{Binding-lDDT} $\uparrow$
  & \textbf{I-RMSD} $\downarrow$
  & \textbf{DockQ} $\uparrow$
  & \textbf{Overall lDDT} $\uparrow$ \\
  \midrule

  \multirow{2}{*}{ESM3-ST}
  & Standard FT
  & $0.517$ {\scriptsize $(0.001)$}
  & $0.103$ {\scriptsize $(0.008)$}
  & $11.42$ {\scriptsize $(0.36)$}
  & $0.098$ {\scriptsize $(0.004)$}
  & \textbf{0.632} {\scriptsize $(0.003)$} \\

  & + Ours
  & \textbf{0.634} {\scriptsize $(0.012)$}
  & \textbf{0.308} {\scriptsize $(0.024)$}
  & \textbf{9.12} {\scriptsize $(0.20)$}
  & \textbf{0.161} {\scriptsize $(0.011)$}
  & $0.623$ {\scriptsize $(0.001)$} \\

  \midrule

  \multirow{2}{*}{AminoAseed}
  & Standard FT
  & $0.557$ {\scriptsize $(0.003)$}
  & $0.152$ {\scriptsize $(0.008)$}
  & $10.44$ {\scriptsize $(0.12)$}
  & $0.130$ {\scriptsize $(0.003)$}
  & \textbf{0.663} {\scriptsize $(0.002)$} \\

  & + Ours
  & \textbf{0.628} {\scriptsize $(0.002)$}
  & \textbf{0.255} {\scriptsize $(0.011)$}
  & \textbf{9.32} {\scriptsize $(0.20)$}
  & \textbf{0.160} {\scriptsize $(0.003)$}
  & $0.648$ {\scriptsize $(0.002)$} \\

  \bottomrule
  \end{tabular}%
  }
\end{minipage}
\end{table*}

\subsection{Train--Test Similarity and Evaluation on Unseen Antigens}
\label{app:strict_split}

We analyze train--test sequence similarity to assess generalization beyond antigens similar to those in the fine-tuning data. Although our RAbD evaluation uses CDR-H3 clusters disjoint from the training set, this separation does not necessarily imply low antigen sequence similarity. The median antigen sequence identity to the training data is $0.968$, and $65\%$ of the RAbD complexes have antigen identity of at least $90\%$. Nevertheless, the benchmark includes $11$ complexes with antigen identity below $30\%$. On this subset, \proposed{} improves Binding-lDDT over Standard FT by $0.156$ with ESM3-ST and $0.097$ with AminoAseed, with improvements also observed in the other interface-focused metrics.

To further evaluate generalization under reduced train--test similarity, we construct a stricter test set comprising $44$ newly released SAbDab complexes~\cite{sabdab} with unseen antigens and CDR-H3 clusters disjoint from those in the fine-tuning data. The median antigen sequence identity to the training data is $0.188$, and no complex reaches $90\%$ antigen identity.

Table~\ref{tab:strict_split} reports reconstruction performance on this stricter test set. \proposed{} improves interface reconstruction for both backbones. Binding-lDDT increases from $0.103$ to $0.308$ with ESM3-ST and from $0.152$ to $0.255$ with AminoAseed, corresponding to absolute gains of approximately $0.205$ and $0.103$, respectively. Inter-lDDT improves by $0.117$ and $0.071$, while DockQ increases by $0.063$ and $0.030$. I-RMSD decreases from $11.42$ to $9.12$~\AA{} with ESM3-ST and from $10.44$ to $9.32$~\AA{} with AminoAseed.


\section{Extended Related Work}
\label{app:related}

\noindent \textbf{Antibody Structure Modeling and Design.}
Deep learning has driven rapid progress in antibody modeling. On the
structure-prediction side, antibody-specific predictors such as
IgFold~\cite{igfold} enable fast and accurate modeling of variable domains,
while generative approaches co-design CDR sequence and structure, including
iterative graph refinement~\cite{jin} and end-to-end full-atom antibody
design~\cite{dymean}. Complementarily, antibody language
models~\cite{AntiBERTa,ablang} learn immunoglobulin-specific sequence
representations, and structure-informed language models have been used to
evolve antibody complexes~\cite{esmif_ab}. These methods operate primarily on
continuous coordinates, graphs, or raw sequences and target structure
prediction or de novo design. Our objective is orthogonal and complementary:
producing \emph{discrete} structure tokens that preserve Ab--Ag interface
geometry, so that token-based multimodal protein language models---which
existing single-chain tokenizers do not support for complexes---can consume
binding-aware structural information.

\smallskip
\noindent \textbf{Relational and Consistency Regularization.}
Our representation-level objective is closely related to relational knowledge
distillation, which transfers structural knowledge by matching pairwise
relations~\cite{rkd} or similarity matrices~\cite{spkd} between two networks,
rather than aligning individual features. We repurpose this idea within a
single tokenizer: instead of distilling across models, we enforce that the
pairwise similarity structure of the encoder representations is preserved
between an original complex and its encode--decode--re-encode reconstruction,
and we focus the constraint on poorly reconstructed interface pairs through
error-based weighting. To our knowledge, such relational consistency has not
been used to preserve binding-relevant geometry in discrete protein structure
tokenizers.

\end{document}